\documentclass[sigconf]{acmart}
\AtBeginDocument{%
  }

\usepackage{algorithm}
\usepackage[noend]{algpseudocode}
\usepackage{subcaption}
\usepackage{multirow}
\usepackage{makecell}
\usepackage{placeins}
\newcommand{\Jprod}{J_{\mathrm{prod}}}
\newcommand{\Jwt}{J_{\mathrm{wt}}}
\newcommand{\Jd}{d_{\mathrm{prod}}}
\newcommand{\Tdot}{T_{\mathrm{dot}}}
\begin{document}

\title{PUCS MinHash: Product-Union Consistent Sampling for Product Jaccard Similarity Estimation}

\author{Raja Sunkara}
\email{rs5cq@mst.edu}
\affiliation{%
  \institution{Missouri University of Science and Technology}
  \city{Rolla}
  \state{Missouri}
  \country{USA}}

\author{Alima Subedi}
\email{asbmr@mst.edu}
\affiliation{%
  \institution{Missouri University of Science and Technology}
  \city{Rolla}
  \state{Missouri}
  \country{USA}}

\author{Sankalpa Pokharel}
\email{sp5rt@mst.edu}
\affiliation{%
  \institution{Missouri University of Science and Technology}
  \city{Rolla}
  \state{Missouri}
  \country{USA}}

\author{Sai Yashwanth Rohith Sathinapalli}
\email{ssmhp@mst.edu}
\affiliation{%
  \institution{Missouri University of Science and Technology}
  \city{Rolla}
  \state{Missouri}
  \country{USA}}

\author{Oluwadamilola Durowoju}
\email{oedxn9@mst.edu}
\affiliation{%
  \institution{Missouri University of Science and Technology}
  \city{Rolla}
  \state{Missouri}
  \country{USA}}

\author{Satish Puri}
\email{satish.puri@mst.edu}
\affiliation{%
  \institution{Missouri University of Science and Technology}
  \city{Rolla}
  \state{Missouri}
  \country{USA}}

\copyrightyear{2027}
\acmYear{2027}
\setcopyright{cc}
\setcctype{by}
\acmConference[KDD '27]{Proceedings of the 33rd ACM SIGKDD Conference on Knowledge Discovery and Data Mining V.1}{August 01--05, 2027}{San Jose, CA, USA}
\acmBooktitle{Proceedings of the 33rd ACM SIGKDD Conference on Knowledge Discovery and Data Mining V.1 (KDD '27), August 01--05, 2027, San Jose, CA, USA}
\acmDOI{10.1145/3862868.3871153}
\acmISBN{979-8-4007-3134-1/2027/08}

\renewcommand{\shortauthors}{Sunkara et al.}

\begin{abstract}

Jaccard similarity underpins large-scale similarity search, and MinHash is its canonical locality-sensitive hashing (LSH) family. For real-valued vectors, existing MinHash methods target the weighted Jaccard similarity ($J_{\mathrm{wt}}$), which models feature intersection and union by element-wise minimum and maximum. We study a different measure, the Product Jaccard index ($J_{\mathrm{prod}}$), which replaces the minimum with a product and the maximum with a probabilistic sum. $J_{\mathrm{prod}}$ arises naturally wherever fractional values behave as independent occurrence probabilities: it is the ratio of the expected intersection to the expected union of independently sampled realizations, the expected overlap of rasterized shapes placed at random within grid cells, and the coefficient underlying the soft Jaccard objective used in image segmentation. Despite these applications, no MinHash scheme estimates $J_{\mathrm{prod}}$: standard weighted MinHash converges to $J_{\mathrm{wt}}$, not $J_{\mathrm{prod}}$.

We introduce Product--Union Consistent Sampling (PUCS), the first MinHash-style sketch for $J_{\mathrm{prod}}$. PUCS models each vector element as an independent Poisson race whose arrivals are thinned by the element's magnitude, so that two objects collide exactly when their earliest retained arrival coincides. We prove that PUCS satisfies the exact collision identity
\begin{equation}
    \Pr[h(A) = h(B)] = J_{\mathrm{prod}}(A, B)
\end{equation}
for all distinct $A, B \in [0, 1]^d$, while identical inputs always collide. PUCS recovers classical MinHash on binary inputs, and we show that $1 - J_{\mathrm{prod}}$ satisfies the triangle inequality. Across geospatial polygon vectors and  cheminformatics fingerprints, PUCS yields low-error estimates of $J_{\mathrm{prod}}$. For geospatial vectors, it attains a target accuracy at shorter signature lengths than existing weighted MinHash baselines. Integrated into a filter-and-refine LSH system, PUCS enables accurate, scalable approximate nearest-neighbor search, with higher recall than FAISS-LSH, whose random-projection hash targets angular rather than Product Jaccard similarity, on shape-similarity queries. \footnote{This work is partially supported by NSF grants \#2344585, \#2504718 and \#2344578.}
\end{abstract}

\ccsdesc[500]{Theory of computation~Sketching and sampling}
\ccsdesc[500]{Information systems~Nearest-neighbor search}

\keywords{similarity search, MinHash, locality-sensitive hashing, Jaccard similarity, Product Jaccard, Sketching, ANN}

\maketitle

\section{Introduction}

Jaccard similarity is a fundamental measure for comparing sets, defined as
the ratio of intersection to union. To compare non-negative real-valued
vectors $x,y \in \mathbb{R}^{d}_{\ge 0}$, the standard generalization is the
\emph{weighted Jaccard similarity}~\cite{ioffe2010improved}
\begin{equation}
  J_{\mathrm{wt}}(x,y) =
  \frac{\sum_{i=1}^{d} \min(x_i,y_i)}{\sum_{i=1}^{d} \max(x_i,y_i)},
\end{equation}
which models feature intersection and union through element-wise minimum and
maximum. This treats the smaller coordinate as contained in the larger within
each dimension---a containment assumption that, as we discuss, systematically
overestimates similarity when fractional values represent partial or uncertain
overlap.

\paragraph{Product Jaccard.}
We study an alternative, the \emph{Product Jaccard index}
\begin{equation}
  J_{\mathrm{prod}}(A,B) =
  \frac{\sum_i A_iB_i}{\sum_i (A_i + B_i - A_iB_i)},
\end{equation}
which replaces the minimum with a product $A_iB_i$ and the maximum with the
probabilistic sum $A_i+B_i-A_iB_i = 1-(1-A_i)(1-B_i)$. The two coincide on
binary inputs, both equal set Jaccard, but differ for fractional values,
where $J_{\mathrm{prod}}(A,B) \le J_{\mathrm{wt}}(A,B)$ always holds. The
distinction is not merely superficial: it reflects two different models of what a
fractional value means. Where $J_{\mathrm{wt}}$ assumes aligned containment,
$J_{\mathrm{prod}}$ treats each coordinate pair as an independent event, so
that $\sum_i A_iB_i$ and $\sum_i(A_i+B_i-A_iB_i)$ are the expected sizes of
the intersection and union of two independently sampled sets. Concretely,
$J_{\mathrm{prod}}(A,B) = \mathbb{E}|S_A \cap S_B|\,/\,\mathbb{E}|S_A \cup S_B|$,
a ratio of expectations under independence, a form that appears across the
co-occurrence and presence--absence literature~\cite{bmc2019Jprod,jprod2019probabilistic}. %

\paragraph{Why $J_{\mathrm{prod}}$ matters.}
This independence semantics makes $J_{\mathrm{prod}}$ the natural measure in
several settings. In geospatial analysis, polygons are rasterized into vectors
of fractional cell occupancies, and the target quantity is the geometric
Intersection-over-Union (IoU). On finite grids, $J_{\mathrm{wt}}$ overestimates
IoU because any overlap within a cell is counted as full alignment~\cite{buddhiBigData}:
it is the largest IoU consistent with the cell occupancies. $J_{\mathrm{prod}}$ is the
expected per-cell overlap when the two shapes are placed independently within each cell,
and it lies strictly inside the range of IoU values that the occupancies allow
(Lemma~\ref{lem:iou_bounds}). In cheminformatics, molecular
fingerprints are real-valued substructure counts, and on binary fingerprints
$J_{\mathrm{prod}}$ reduces to the Tanimoto coefficient, the field's standard
measure. In deep learning, the soft Jaccard (soft-IoU) objective for image
segmentation optimizes a coefficient of the same form, with $A$ the predicted
probabilities and $B$ the ground truth~\cite{softJaccardCVPR2014,softJaccardLoss2016,jaccardLossNeurips2023}. In collaborative filtering over
continuous engagement vectors, $J_{\mathrm{prod}}$ avoids the containment bias
of $J_{\mathrm{wt}}$: if user $A$ engages a category at $0.6$ and user $B$ at
$0.5$, $J_{\mathrm{wt}}$ credits the full $\min = 0.5$, whereas
$J_{\mathrm{prod}}$ scores the joint interaction as $0.6 \times 0.5 = 0.3$,
penalizing weak, unaligned activity~\cite{bag2019efficient}.

\paragraph{The hashing gap.}
LSH families are defined relative to a specific similarity, and MinHash is the
LSH family for Jaccard~\cite{wu2020review}. Highly
optimized weighted MinHash algorithms exist (consistent weighted
sampling~\cite{ioffe2010improved} and rejection
sampling~\cite{shrivastava2016simple}) but all of them estimate
$J_{\mathrm{wt}}$; none estimates $J_{\mathrm{prod}}$. The obvious workaround of
independently thresholding each vector and running standard MinHash fails,
because it estimates the expectation of a ratio rather than the ratio of
expectations that defines $J_{\mathrm{prod}}$. Nor can the closely related
continuous Tanimoto $T_{\mathrm{dot}}$ (which shares the numerator
$\langle A,B\rangle$ but uses squared-$\ell_2$ terms in the denominator) be
MinHashed at all: an LSH family with $\Pr[h(a)=h(b)] = \mathrm{sim}(a,b)$
requires $1-\mathrm{sim}$ to satisfy the triangle
inequality~\cite{charikar2002similarity}, and $T_{\mathrm{dot}}$ does not.
$J_{\mathrm{prod}}$, by contrast, does satisfy this condition,
leaving open the question of whether a MinHash for it exists.

\paragraph{Contributions.}
We answer this affirmatively with \emph{Product--Union Consistent Sampling}
(PUCS), and make the following contributions:
\begin{enumerate}
  \item We study the Product Jaccard index for real-valued vectors and
    relate it to weighted Jaccard and continuous Tanimoto, proving
    $J_{\mathrm{prod}} \le J_{\mathrm{wt}}$ and
    $J_{\mathrm{prod}} \le T_{\mathrm{dot}}$ on $[0,1]^d$. For rasterized polygons we show
    that the occupancies only bound the IoU, that $J_{\mathrm{wt}}$ is the upper end of this
    range, and that $J_{\mathrm{prod}}$ lies strictly inside it, extending the
    polygon-overlap estimator of~\cite{azevedo2005estimating} to a full
    Jaccard-style similarity.
  \item We introduce PUCS, a MinHash-style scheme that models each element as a
    magnitude-thinned Poisson race with arrivals shared by all objects and private
    acceptance coins, and prove the exact collision identity
    \begin{equation}
      \Pr[h(A) = h(B)] = J_{\mathrm{prod}}(A,B)
      \quad \text{for all distinct } A,B \in [0,1]^d,
    \end{equation}
    while identical inputs always collide. This extends the classical MinHash
    guarantee from binary sets to fractional vectors and recovers it exactly on
    binary inputs.
  \item We show that $1-J_{\mathrm{prod}}$ satisfies the triangle inequality and
    characterize it precisely: it is a metric on binary vectors, but on fractional
    vectors self-distances are positive, so it is a metric-like rather than a metric
    distance. Pivot-based pruning remains exact.
  \item We build a filter-and-refine ANN system on PUCS signatures and evaluate
    it on geospatial data showing
    lower estimation error at shorter signatures than weighted MinHash and
    higher recall than FAISS-LSH for shape-similarity search. We evaluate the accuracy of PUCS in estimating $J_{\mathrm{prod}}$ on count-based Morgan fingerprints from the SureChEMBL and ZINC20 datasets (Cheminformatics domain).
\end{enumerate}

The remainder of the paper formalizes the model (\S3), presents PUCS and its
analysis (\S4), and reports experiments (\S5).

\section{Related Work}

\paragraph{Jaccard similarity.}
Jaccard similarity, the ratio of intersection to union, drives similarity search
over text, sets, graphs, shapes~\cite{liu2019,liu2020}, images~\cite{chum2008near},
trajectories~\cite{10.1145/3274895.3274943}, chemical fingerprints, gene
expressions, and probability distributions. It has been generalized from sets to
2D shapes (polygon intersection/union), count histograms, and non-negative real
vectors, where it is known as weighted (or generalized) Jaccard similarity
$J_{\mathrm{wt}}$~\cite{ioffe2010improved} and, in cheminformatics, as the
Tanimoto coefficient~\cite{tanimoto1958}. We study Product Jaccard
($J_{\mathrm{prod}}$), which differs from both weighted Jaccard and Probability
Jaccard. Since
$J_{\mathrm{wt}}(A,B)=\sum_i\min(A_i,B_i)/\sum_i\max(A_i,B_i)$ counts any
overlapping mass within a grid cell as perfectly aligned, it overestimates
similarity on finite-resolution rasterizations~\cite{buddhiBigData}---the bias
that motivates $J_{\mathrm{prod}}$ for polygonal vectors.

\paragraph{MinHash algorithms.}
MinHash is the LSH family for Jaccard similarity; its weighted variants estimate
$J_{\mathrm{wt}}$ through consistent weighted
sampling~\cite{ioffe2010improved} or rejection
sampling~\cite{shrivastava2016simple,SRMinHash,polyss2026}, producing simil-arity-preserving
signatures that serve as compact vector proxies~\cite{wu2020review}. PUCS
instead thins Poisson arrival times by occupancy values, so its collision
probability is exactly $J_{\mathrm{prod}}$ rather than $J_{\mathrm{wt}}$, a
guarantee no weighted MinHash offers. Faster weighted samplers include
BagMinHash~\cite{ertl2018bagminhash} and DartMinHash~\cite{christiani2020dartminhash},
and $b$-bit minwise hashing~\cite{li2010bbit} stores only a few bits of each hash,
which applies to PUCS hashes unchanged. Because
$J_{\mathrm{prod}}=\langle A,B\rangle/(\|A\|_1+\|B\|_1-\langle A,B\rangle)$, it can also be
estimated from inner-product sketches together with stored $L_1$ norms, using random
projections such as SimHash~\cite{charikar2002similarity} and
CountSketch~\cite{charikar2002finding}, or sampling methods such as priority
sampling~\cite{duffield2007priority}; weighted minwise sampling is known to beat
linear sketches on sparse vectors~\cite{bessa2023weighted,daliri2024sampling}.
Unlike these sketches, PUCS hashes can be bucketed directly for LSH. For polygons,
PolyMinHash~\cite{alimaGIS2025} applies rejection sampling in continuous 2D
space over original geometries; PUCS complements it by estimating IoU directly
from rasterized or quadtree-compressed vectors, avoiding point-in-polygon tests.
On the distributional side, our work relates to the Probability Jaccard
index~\cite{moultonProbMinHash2018, Ertl_2020} and its estimators (Chum
MinHash~\cite{chum2008near, moultonProbMinHash2018}, which we evaluate as a
baseline, and ProbMinHash~\cite{Ertl_2020}), but these target a different index
and do not apply to $J_{\mathrm{prod}}$. Finally, the closely related continuous
Tanimoto $T_{\mathrm{dot}}$ admits no MinHash at all: an LSH family with
$\Pr[h(a){=}h(b)]{=}\mathrm{sim}(a,b)$ requires $1{-}\mathrm{sim}$ to satisfy the
triangle inequality~\cite{charikar2002similarity}, which $T_{\mathrm{dot}}$
violates while $J_{\mathrm{prod}}$ satisfies; triangle-inequality
bounds have likewise been used to prune Tanimoto-similarity neighborhoods of
real-valued vectors~\cite{tanimotoNoTriangle2021}.

\paragraph{Shape similarity search.}
In GIS and spatial databases, shape similarity is computed from polygons and
their raster representations~\cite{azevedo2005estimating, buddhiBigData,
alimaGIS2025,GeoLogHash2026}, with applications including
solar-flare detection and pathology image
analysis~\cite{pillai2013filter}. Exact IoU for a polygon
pair is quadratic-time, whereas vector-based $J_{\mathrm{prod}}$ and
$J_{\mathrm{wt}}$ are linear-time approximations carrying MinHash guarantees. Our
formulation extends the polygon-overlap estimator
of~\cite{azevedo2005estimating}, which first used products of fractional
occupancies to approximate intersection area, into a full Jaccard-style
similarity with an exact hashing scheme.

\section{Problem Formulation}
\newtheorem{remark}{Remark}

\newcommand{\zerovec}{\mathbf{0}}
\newcommand{\onevec}{\mathbf{1}}

\newcommand{\Bern}{\operatorname{Bern}}

We formalize the weighted vector similarity model considered in this work and the hashing objective we seek to achieve.

\subsection{Weighted Vector Representation}
Let $\mathcal{R}$ be a finite index set of $d$ vector elements, for example the cells of a grid laid over a spatial domain.
Each object $X$ is represented as a weighted vector
\[
X=(X_r)_{r\in\mathcal{R}}, \qquad X_r\in[0,1],
\]
where $X_r$ denotes the fractional value of element $r$; we identify $[0,1]^{\mathcal{R}}$ with $[0,1]^d$.

Values $X_r=0$ and $X_r=1$ correspond to the minimum and maximum degree of membership for a vector element respectively, while intermediate values represent partial membership.  
Thus two objects $A,B\in[0,1]^{\mathcal{R}}$ are represented as weighted vectors whose entries encode the proportion of membership within each vector element.

\subsection{Similarity Measures on Fractional Occupancies}

For real-valued inputs, we defined two Jaccard similarity measures for weighted vectors earlier -- Weighted and Product Jaccard similarity. $\Jprod$ and $\Jwt$ coincide on binary inputs. We can compare the numerator and denominator of $\Jprod$ and $\Jwt$ to find the relationship between them. If $A_r,B_r\in\{0,1\}$ for all $r$, then
\[
A_rB_r=\min(A_r,B_r),
\qquad
A_r+B_r-A_rB_r=\max(A_r,B_r),
\]
and therefore
\[
J_{\mathrm{prod}}(A,B)=J_{\mathrm{wt}}(A,B).
\]

For fractional element values, Product Jaccard is always bounded above by weighted Jaccard.

\begin{lemma}
\label{lem:prod_le_wt}
For any $A,B\in[0,1]^{\mathcal{R}}$, $\Jprod(A,B)\le \Jwt(A,B)$, with equality when the inputs are binary.
\end{lemma}

\begin{proof}
For each element $r$, since $A_r,B_r\in[0,1]$, we have $A_rB_r\le\min(A_r,B_r)$ and $A_r+B_r-A_rB_r\ge\max(A_r,B_r)$, with equality when $A_r,B_r\in\{0,1\}$. Summing over $r$ and taking the ratio of the non-negative sums gives the claim.
\end{proof}

\begin{figure}[ht]
    \centering
    \includegraphics[width=0.4\linewidth]{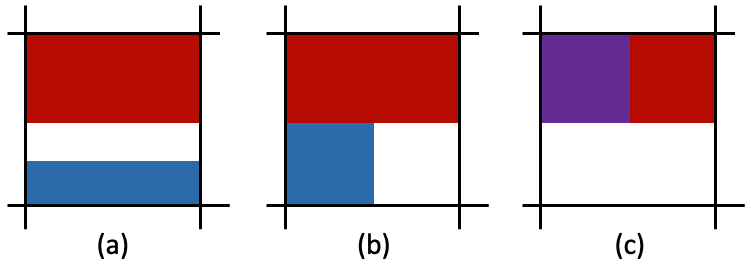}
    \caption{Illustration of the relationship between different measures of Jaccard similarities - $J_{\mathrm{prod}}, J_{\mathrm{wt}}$ and $J_{\mathrm{poly}}$. $J_{\mathrm{poly}}$ is IoU. Three configurations of polygon--polygon overlap within a grid cell. The red and blue regions correspond to two different polygons and occupy 60\% ($0.6$) and 25\% ($0.25$) of the cell area. For all cases, the weighted Jaccard estimate uses union $=\max(0.6,0.25)=0.6$ and intersection $=\min(0.6,0.25)=0.25$, giving $J_{\mathrm{wt}} = 0.25/0.6 \approx 0.42$. The product Jaccard estimate uses intersection $=0.6\times0.25=0.15$ and union $=0.6+0.25-0.15=0.70$, giving $J_{\mathrm{prod}}\approx0.21$. (a) Disjoint regions: true union $=0.85$ and intersection $=0$. $J_{\mathrm{poly}}$ = 0. (b) Regions touching but not overlapping: true union $=0.85$ and intersection $=0$. $J_{\mathrm{poly}}$ = 0. (c) One region fully contained in the other: true union $=0.6$ and intersection $=0.25$. $J_{\mathrm{poly}}$ = 0.42.}
    \label{fig:jaccardpreser}
\end{figure}

\begin{table}[ht]
\centering
\caption{Comparison of true polygon similarity ($J_{\mathrm{poly}}$) and occupancy-based similarities for the three configurations shown in Fig.~\ref{fig:jaccardpreser}.}
\label{tab:jaccard_preservation_cases}
\begin{tabular}{lccc}
\toprule
\textbf{Similarity} &  \makecell{\textbf{Disjoint}\\\textbf{(Fig.~\ref{fig:jaccardpreser}(a))}} & \makecell{\textbf{Touch}\\\textbf{(Fig.~\ref{fig:jaccardpreser}(b))}} & \makecell{\textbf{Overlap}\\\textbf{(Fig.~\ref{fig:jaccardpreser}(c))}} \\
\midrule
$J_{\mathrm{poly}}$ & 0.00 & 0.00 & 0.42 \\
$J_{\mathrm{wt}}$   & 0.42 & 0.42 & 0.42 \\
$J_{\mathrm{prod}}$ & 0.21 & 0.21 & 0.21 \\
\bottomrule
\end{tabular}
\end{table}

\paragraph{Geometric IoU}
Our motivating application compares polygons $P$ and $Q$ by their Intersection-over-Union $J_{\mathrm{poly}}(P,Q)=\mathrm{Area}(P\cap Q)/\mathrm{Area}(P\cup Q)$, which serves as ground truth~\cite{prefixFilter}. On a grid of equal-area cells, let $a_r$ and $b_r$ be the fractions of cell $r$ covered by $P$ and $Q$, and $i_r$ the fraction covered by $P\cap Q$. With $S=\sum_r(a_r+b_r)$ and $f(I)=I/(S-I)$, the three similarities share one form and differ only in the per-cell overlap summed into $I$:
\[
J_{\mathrm{poly}}=f\Bigl(\sum_r i_r\Bigr),\quad
\Jwt=f\Bigl(\sum_r \min(a_r,b_r)\Bigr),\quad
\Jprod=f\Bigl(\sum_r a_rb_r\Bigr).
\]
The occupancy vectors determine $i_r$ only up to the Fréchet bounds $\max(0,a_r+b_r-1)\le i_r\le\min(a_r,b_r)$.

\begin{lemma}[Occupancies bound the IoU]
\label{lem:iou_bounds}

Let \newline $J_{\mathrm{low}}=f\bigl(\sum_r\max(0,a_r+b_r-1)\bigr)$. Then
\begin{enumerate}
\item $J_{\mathrm{low}}\le J_{\mathrm{poly}}\le \Jwt$, and both bounds are attained by regions with the same occupancies;
\item $J_{\mathrm{low}}\le\Jprod\le\Jwt$, with strict inequalities if some cell is partially covered by both polygons;
\item hence, over all regions consistent with the occupancies, $\Jprod$ has a smaller worst-case error than $\Jwt$:
$\max(\Jprod-J_{\mathrm{low}},\,\Jwt-\Jprod)<\Jwt-J_{\mathrm{low}}$ in the strict case.
\end{enumerate}
\end{lemma}

\begin{proof}
$f$ is strictly increasing on $[0,S/2]$, so (1) follows from the Fréchet bounds, which are attained by nesting the two regions within each cell or by making them overlap as little as possible. For (2), $a_rb_r\le\min(a_r,b_r)$ and $a_rb_r-\max(0,a_r+b_r-1)=\min\bigl(a_rb_r,(1-a_r)(1-b_r)\bigr)\ge0$, both strict when $0<a_r,b_r<1$. Statement (3) follows from (1) and (2).
\end{proof}

Figure~\ref{fig:jaccardpreser} illustrates Lemma~\ref{lem:iou_bounds} on a single cell: the occupancies leave the IoU $J_{\mathrm{poly}}$ undetermined between $J_{\mathrm{low}}$ and $J_{\mathrm{wt}}$, and $J_{\mathrm{prod}}$ lies inside this range. Table~\ref{tab:jaccard_preservation_cases} summarizes the Jaccard similarities shown in Fig.~\ref{fig:jaccardpreser}. The same occupancies allow any IoU between $0$ and $0.42$: $J_{\mathrm{wt}}$ is the largest of these values and $J_{\mathrm{prod}}$ lies inside the range (Lemma~\ref{lem:iou_bounds}). $\Jwt$ is thus the largest IoU consistent with the occupancies~\cite{buddhiBigData}: it is exact only if the two regions are nested within every cell. $\Jprod$ is the value under random placement. If the two regions are placed independently and uniformly within each cell, then $\mathbb{E}[i_r]=a_rb_r$, so $\Jprod=\mathbb{E}[I]/\mathbb{E}[S-I]$ is a ratio of expectations, and $\mathbb{E}[J_{\mathrm{poly}}]\ge\Jprod$ by Jensen's inequality since $f$ is convex. $\Jprod$ is therefore not an unbiased estimator of the IoU in general. For example, two regions covering $0.6$ and $0.25$ of a single cell can have any IoU in $[0,0.42]$; $\Jwt=0.42$ is the upper end and $\Jprod=0.21$ lies inside. %

\begin{lemma}[Product Jaccard vs continuous Tanimoto]
\label{lemmaTanimoto}
For any non-zero $A,B\in[0,1]^{\mathcal{R}}$, $\Jprod(A,B)\le \Tdot(A,B)$, where $\Tdot(A,B)=\langle A,B\rangle/(\|A\|_2^2+\|B\|_2^2-\langle A,B\rangle)$.
\end{lemma}

\begin{proof}
Write $P=\langle A,B\rangle\ge0$, so that $\Jprod=P/D_J$ with $D_J=\|A\|_1+\|B\|_1-P$ and $\Tdot=P/D_T$ with $D_T=\|A\|_2^2+\|B\|_2^2-P$. For every $t\in[0,1]$, $t^2\le t$, hence $\|A\|_2^2\le\|A\|_1$, $\|B\|_2^2\le\|B\|_1$, and $D_T\le D_J$. By Cauchy--Schwarz, $D_T\ge\|A\|_2^2+\|B\|_2^2-\|A\|_2\|B\|_2=(\|A\|_2-\|B\|_2)^2+\|A\|_2\|B\|_2>0$. A non-negative numerator over a larger positive denominator is smaller, so $\Jprod\le\Tdot$.
\end{proof}

\subsection{Distance Properties}
\begin{proposition}
\label{sec:triangleInqProof}
$\Jd = 1 - \Jprod$ satisfies the triangle inequality on $[0,1]^d\setminus\{\zerovec\}$.
\end{proposition}
\noindent{The proof is in Appendix~\ref{prop:triangle}.}

The triangle inequality does not make $\Jd$ a metric.

\begin{proposition}
\label{prop:distance}
On $[0,1]^d\setminus\{\zerovec\}$, $\Jd$ is non-negative and symmetric, and $\Jd(x,y)=0$ if and only if $x=y\in\{0,1\}^d$. For fractional $x$, $\Jd(x,x)>0$, and it can exceed $\Jd(x,y)$: for $x=(0.5)$ and $y=(1)$, $\Jd(x,x)=2/3>\Jd(x,y)=1/2$.
\end{proposition}

\begin{proof}
$\Jd(x,y)=N(x,y)/\sum_i(x_i+y_i-x_iy_i)$ with $N(x,y)=\sum_i\bigl(x_i(1-y_i)+y_i(1-x_i)\bigr)$, which vanishes only if $x_i=y_i\in\{0,1\}$ for all $i$. The example is a direct computation.
\end{proof}

Hence $\Jd$ is the Jaccard metric on binary vectors, while on fractional vectors it is a \emph{dislocated} (metric-like) distance: self-distances are positive. Pivot-based pruning in metric indexes uses only 
\[
    |\Jd(q,p)-\Jd(p,o)| \le \Jd(q,o),
\]
which follows from symmetry and the triangle inequality, so it remains exact. What fails are shortcuts that assume $\Jd(x,x)=0$; for example, a query need not be its own nearest neighbor.

\subsection{Hashing Objective}
Our goal is a family of hash functions $h$, each a deterministic function of its input once its random seeds are fixed, whose collision probability over the seeds equals the Product Jaccard similarity of distinct inputs:
\[
\Pr[h(A)=h(B)] = \Jprod(A,B),
\qquad A\neq B\in[0,1]^{\mathcal{R}}.
\]
The requirement is stated for distinct inputs because $\Jprod(X,X)<1$ for fractional $X$, whereas any hash function has $\Pr[h(X)=h(X)]=1$. On binary vectors it is the classical MinHash identity. Such a family gives unbiased sketch-based estimates of $\Jprod$ and is locality-sensitive for $\Jprod$ on distinct pairs (Section~\ref{sec:pucs}).

\section{PUCS Algorithm and Theoretical Guarantees}\label{sec:pucs}
We first recall two classical facts that view MinHash as a race between exponential clocks, then define PUCS, prove its collision probability, and bound its running time.

\subsection{Background: MinHash as an Exponential Race}

\begin{lemma}[Exponential race~\cite{kingman1993poisson}]
\label{lem:exp_race}
Let $X_1,\ldots,X_n$ be independent exponential random variables with rates
$\lambda_1,\ldots,\lambda_n$, and let $X=\min_i X_i$ and $I=\arg\min_i X_i$. Then
\[
X \sim \mathrm{Exp}\Bigl(\sum_i \lambda_i\Bigr), \qquad
\Pr[I=i] = \frac{\lambda_i}{\sum_j \lambda_j}, \qquad X \perp I.
\]
\end{lemma}

\begin{lemma}[MinHash as an exponential race~\cite{broder1997resemblance}]
\label{lem:minhash_exp_race}
Let $\mathcal{R}$ be a finite index set and draw independent $T_r \sim \mathrm{Exp}(1)$, $r\in\mathcal{R}$.
For a subset $A \subseteq \mathcal{R}$ let $h(A) = \arg\min_{r \in A} T_r$.
Then for any $A,B \subseteq \mathcal{R}$ with $A \cup B \neq \emptyset$,
$\Pr[h(A) = h(B)] = |A \cap B|/|A \cup B|$.
\end{lemma}

Equivalently, $T_r$ is the first arrival of a unit-rate Poisson process on element $r$, and MinHash returns the element whose first arrival comes earliest. PUCS keeps the whole arrival stream of every element and lets each object accept or reject each arrival. Its analysis uses the following standard property of Poisson processes.

\begin{lemma}[Thinning into classes~\cite{kingman1993poisson}]
\label{lem:first-arrival-thinned}
For each $r\in\mathcal{R}$ let $\{T_{r,k}\}_{k\ge1}$ be the arrival times of a unit-rate Poisson process (a Poisson point process, PPP), independent across $r$. Assign each point $(r,k)$ to class $c\in\{1,\dots,m\}$ with probability $p_{r,c}$, or to no class with probability $1-\sum_c p_{r,c}$, independently across points and of the arrival times. Let $T^{c}=\inf\{T_{r,k}:(r,k)\text{ is in class }c\}$. Then $T^{1},\dots,T^{m}$ are independent and $T^{c}\sim\mathrm{Exp}(\Lambda_c)$ with $\Lambda_c=\sum_r p_{r,c}$.
\end{lemma}

\begin{proof}
By the colouring theorem, the points of class $c$ on element $r$ form a PPP of rate $p_{r,c}$, and these processes are independent across $r$ and $c$. By superposition, the points of class $c$ form a PPP of rate $\Lambda_c$, independent across $c$, and the first point of a PPP of rate $\Lambda_c$ is $\mathrm{Exp}(\Lambda_c)$-distributed.
\end{proof}

\subsection{The PUCS Hash}

PUCS turns the MinHash race into a weighted one. Every element $r$ carries a stream of candidate arrivals $(r,k)$ that is shared by all objects, and an object $X$ keeps each arrival independently with probability $X_r$. The hash is the earliest kept arrival.

\begin{figure}[t]
    \centering
    \includegraphics[width=\linewidth]{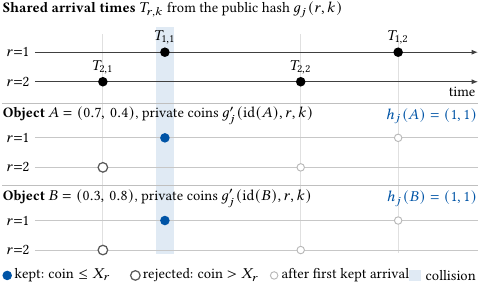}
    \caption{One PUCS trial on two elements. Top: the arrival times $T_{r,k}$ come from the public hash $g_j$ and are the same for every object. Below: each object keeps an arrival $(r,k)$ when its private coin $g'_j(\mathrm{id}(X),r,k)$ is at most $X_r$, and its hash is its earliest kept arrival. Here $A$ and $B$ reject $T_{2,1}$ with independent coins and both keep $T_{1,1}$, so $h_j(A)=h_j(B)=(1,1)$. Over the seeds, this collision has probability $\Jprod(A,B)=0.53/1.67\approx0.32$ (Theorem~\ref{thm:collision}).}
    \Description{Two time axes, one per element, show shared black arrival points. Below, one block per object marks each arrival as kept (filled), rejected (open) or later than the first kept arrival (faint). Both objects first keep arrival T(1,1), which is highlighted as the collision.}
    \label{fig:PUCS}
\end{figure}

\paragraph{Hash family.}
A signature has $L$ hashes. For each trial $j\le L$ we use two seeded hash functions $g_j$ and $g'_j$ with values in $(0,1)$, independent of each other and across trials; as usual for MinHash, we model them as truly random.
\begin{itemize}
\item \emph{Public arrivals.} For every element $r$, the gaps $\Delta_{j,r,k}=-\ln\bigl(1-g_j(r,k)\bigr)$, $k\ge1$, are i.i.d.\ $\mathrm{Exp}(1)$, so $T_{j,r,k}=\sum_{i\le k}\Delta_{j,r,i}$ are the arrival times of a unit-rate PPP. They do not depend on the input and are the same for every object.
\item \emph{Private acceptance.} Object $X$ keeps arrival $(r,k)$ if $u^{(X)}_{j,r,k}=g'_j\bigl(\mathrm{id}(X),r,k\bigr)\le X_r$, where $\mathrm{id}(X)$ is a content hash of $X$ (a hash of its non-zero coordinates and values), which we take to be injective.
\end{itemize}
The $j$-th hash of $X\neq\zerovec$ is the identifier of its earliest kept arrival,
\begin{equation}
\label{eq:pucs_hash}
h_j(X)=\arg\min\bigl\{\,T_{j,r,k}\;:\;u^{(X)}_{j,r,k}\le X_r\,\bigr\}\in\mathcal{R}\times\mathbb{N}.
\end{equation}
Once the seeds are fixed, $h_j$ is a deterministic function of the vector: equal vectors always receive equal hashes. As for MinHash, probabilities below are over the seeds. Figure~\ref{fig:PUCS} illustrates one trial.

\subsection{Collision Probability}

\begin{theorem}[Collision probability]
\label{thm:collision}
Let $A\neq B$ be non-zero vectors in $[0,1]^{\mathcal{R}}$. Then for every trial $j$,
\[
\Pr[h_j(A)=h_j(B)] = \Jprod(A,B),
\]
while $\Pr[h_j(X)=h_j(X)]=1$ for every non-zero $X$.
\end{theorem}

\begin{proof}
The second claim holds because $h_j$ is a deterministic function of $X$ once the seeds are fixed. Let $A\neq B$. Then $\mathrm{id}(A)\neq\mathrm{id}(B)$, so the acceptance variables $u^{(A)}_{j,r,k}$ and $u^{(B)}_{j,r,k}$ are independent $\mathrm{Unif}(0,1)$ variables, independent of the arrivals. Assign each arrival $(r,k)$ to one of three classes: kept by both objects (probability $A_rB_r$), kept by $A$ only (probability $A_r(1-B_r)$), or kept by $B$ only (probability $(1-A_r)B_r$). By Lemma~\ref{lem:first-arrival-thinned}, the first arrivals $T^{\cap}$, $T^{A\setminus B}$, $T^{B\setminus A}$ of the three classes are independent exponentials with rates
\[
\Lambda^{\cap}=\sum_r A_rB_r,\quad
\Lambda^{A\setminus B}=\sum_r A_r(1-B_r),\quad
\Lambda^{B\setminus A}=\sum_r (1-A_r)B_r .
\]
Ties occur with probability zero. Consider the earliest arrival kept by either object. If it is kept by both, it is the earliest kept arrival of each object, so $h_j(A)=h_j(B)$. If it is kept by $A$ only, it equals $h_j(A)$ but is not kept by $B$, so $h_j(A)\neq h_j(B)$; the case of $B$ only is symmetric. Hence $h_j(A)=h_j(B)$ exactly when $T^{\cap}<\min\{T^{A\setminus B},T^{B\setminus A}\}$, and by Lemma~\ref{lem:exp_race}
\begin{align*}
\Pr[h_j(A)=h_j(B)]
&=\frac{\Lambda^{\cap}}{\Lambda^{\cap}+\Lambda^{A\setminus B}+\Lambda^{B\setminus A}}\\
&=\frac{\sum_r A_rB_r}{\sum_r(A_r+B_r-A_rB_r)}
=\Jprod(A,B). \qedhere
\end{align*}
\end{proof}

Since the trials are independent, the fraction of matching hashes
\[
\hat J=\frac1L\sum_{j=1}^{L}\mathbf{1}\{h_j(A)=h_j(B)\}
\]
is an unbiased estimator of $\Jprod(A,B)$ for $A\neq B$, with variance $\Jprod(1-\Jprod)/L$.

\begin{remark}[Why the coins are private]
\label{rem:private}
If $A$ and $B$ shared their acceptance variables, an arrival would be kept by both iff $u\le\min(A_r,B_r)$ and by either iff $u\le\max(A_r,B_r)$, and the same argument would give
\[
\Pr[h(A)=h(B)]=\frac{\sum_r\min(A_r,B_r)}{\sum_r\max(A_r,B_r)}=\Jwt(A,B).
\]
Independent private coins are what produce $\Jprod$. For the same reason, $\Jprod(X,X)=\sum_rX_r^2\big/\sum_r(2X_r-X_r^2)$, which is below $1$ for fractional $X$, is the collision probability of two independently thinned copies of $X$, not of $X$ with itself. PUCS is therefore a coordinated sketch of independently thinned realizations: distinct inputs collide with probability exactly $\Jprod$, and identical inputs always collide.
\end{remark}

\begin{lemma}[Reduction to MinHash]
\label{lem:binary}
On binary vectors, PUCS is classical MinHash: for distinct $A,B\in\{0,1\}^{\mathcal{R}}$, $\Pr[h_j(A)=h_j(B)]=|A\cap B|/|A\cup B|$.
\end{lemma}

\begin{proof}
If $X_r=1$, every arrival of element $r$ is kept, so its first arrival $T_{j,r,1}\sim\mathrm{Exp}(1)$ is its earliest kept arrival; if $X_r=0$, none is kept. The hash is therefore the active element with the smallest $T_{j,r,1}$, which is the race of Lemma~\ref{lem:minhash_exp_race}.
\end{proof}

\subsection{Using PUCS for LSH}
\label{sec:lsh}
Theorem~\ref{thm:collision} has four consequences for locality-sensitive hashing.
\begin{itemize}
\item \emph{Banding.} For distinct vectors each hash collides with probability exactly $\Jprod$, so with $r$ bands of $m$ rows, a pair becomes a candidate with probability $1-(1-\Jprod^{\,m})^{r}$. The family is $(s_1,s_2,s_1,s_2)$-sensitive for any $s_1>s_2$, and the standard LSH analysis~\cite{charikar2002similarity}, including $\rho=\log(1/s_1)/\log(1/s_2)$, applies with thresholds stated in terms of $\Jprod$.
\item \emph{Duplicates.} Exact duplicates always collide. A near-duplicate $B\approx A$ collides with probability close to $\Jprod(A,A)<1$ per hash, so it is retrieved only as reliably as its $\Jprod$ value implies.
\item \emph{Thresholds.} $\Jprod(x,x)$ can be well below $1$ (it is $0.11$ for a vector of $0.2$s), so the largest attainable similarities depend on the data, and the band threshold $(1/r)^{1/m}$ should be set for that range; $(r,m)=(128,4)$ gives about $0.30$.
\item \emph{Guarantees.} Since a vector need not be its own nearest neighbor (Proposition~\ref{prop:distance}), retrieval guarantees are stated in terms of $\Jprod$ values rather than distance from the query.
\end{itemize}

\subsection{Algorithm and Running Time}

Algorithm~\ref{alg:pucs} computes $h_j(X)$. It visits the non-zero elements in decreasing order of weight (line~2). For each element it walks along the public arrival stream (line~5) and stops at the first arrival that is kept (lines~7--8) or that is no earlier than the best arrival found so far (line~6), since no later arrival of that element can win. Repeating it for $j=1,\dots,L$ gives a signature of length $L$. The source code of PUCS is shared on GitHub~\footnote{\url{https://github.com/yash07R/pucs-minhash-experiments}}.

\begin{algorithm}[t]
\caption{PUCS hash $h_j(X)$ for trial $j$}
\label{alg:pucs}
\begin{algorithmic}[1]
\Require $X\in[0,1]^{\mathcal{R}}$, $X\neq\zerovec$; seeded hashes $g_j,g'_j$
\State $t^*\gets+\infty$
\For{each $r$ with $X_r>0$, in decreasing order of $X_r$}
    \State $t\gets0$;\ $k\gets0$
    \Loop
        \State $k\gets k+1$;\ $t\gets t-\ln\bigl(1-g_j(r,k)\bigr)$ \Comment{public arrival $T_{j,r,k}$}
        \State \textbf{if} $t\ge t^*$ \textbf{then break} \Comment{cannot beat the best}
        \If{$g'_j(\mathrm{id}(X),r,k)\le X_r$} \Comment{private coin}
            \State $t^*\gets t$;\ $(r^*,k^*)\gets(r,k)$;\ \textbf{break}
        \EndIf
    \EndLoop
\EndFor
\State \Return $(r^*,k^*)$
\end{algorithmic}
\end{algorithm}

\begin{proposition}[Running time]
\label{prop:runtime}
Let $S=\{r:X_r>0\}$ and $X_{\max}=\max_r X_r$. Algorithm~\ref{alg:pucs} returns $h_j(X)$ for any visiting order, and with the decreasing order it generates at most $|S|\,(1+1/X_{\max})$ arrivals in expectation, that is $O(|S|/X_{\max})$, independent of the smallest non-zero weight.
\end{proposition}

\begin{proof}
For each element, only its first kept arrival can be the earliest kept arrival overall, and line~6 skips only arrivals later than one already kept; so the algorithm returns the minimum in~\eqref{eq:pucs_hash}, whatever the order. The first element visited has weight $X_{\max}$. It generates a geometric number of arrivals with mean $1/X_{\max}$, after which $t^*\le C$, where $C\sim\mathrm{Exp}(X_{\max})$ is the time of its first kept arrival. Every later element $r$ generates the arrivals of its own stream up to time $t^*$, plus at most one more. Its stream is independent of $t^*$, which is determined by the elements visited before it, so the expected number is at most $1+\mathbb{E}[t^*]\le1+\mathbb{E}[C]=1+1/X_{\max}$. Summing over $S$ gives the bound.
\end{proof}

Without the ordering, a small first weight $X_r$ costs about $1/X_r$ arrivals before any candidate exists, and the expected cost is only bounded by $O\bigl(\sum_{r\in S}1/X_r\bigr)$.  In practice the ordering removes almost all of this cost and leaves every hash unchanged (Appendix~\ref{app:ordering}): with one weight $10^{-4}$ visited first among $50$, the arrivals per hash drop from $10{,}299$ to $54$.

\section{Experiments}
We compare PUCS with existing weighted MinHash approaches and evaluate performance across multiple real-world polygon datasets. We also used molecular fingerprints from the Cheminformatics domain~\cite{gaulton2012chembl,papadatos2016surechembl,irwin2020zinc20}. %

\subsection{Datasets}
\textbf{Polygonal data}. We evaluate PUCS algorithm on real-world polygon datasets from the UCR Spatio-temporal Active Repository (UCR STAR)~\cite{GVE+19}, a publicly available collection of geospatial datasets. Each polygon is transformed into a fixed-length vector using a quadtree-based spatial encoding. Table~\ref{tab:datasets} summarizes the datasets used in our experiments, including the number of polygons and the
dimensionality of the quadtree vectors. As described in~\cite{buddhiBigData}, a global quadtree was constructed over the normalized and centered polygons using approximately 13.5\% of the total polygons to construct the initial quadtree grid. 
Additional details about grid encoding are provided in Fig.~\ref{fig:grid} (Appendix) and~\cite{buddhiBigData}. 

\textbf{Cheminformatics data}. We evaluate PUCS on two chemical compound datasets: SureChEMBL~\cite{papadatos2016surechembl}, a database of compounds extracted from the patent literature, and ZINC20~\cite{irwin2020zinc20}, a database of purchasable compounds for virtual screening.
Molecules are represented as SMILES strings and converted to $2048$-dimensional Morgan
(ECFP4-style) circular fingerprints (radius $=2$) using RDKit's count-based fingerprint
generator. Each fingerprint is normalized by its maximum bin count, yielding non-negative
feature vectors in $[0,1]^{2048}$. For each dataset, we compare $3{,}000$ query vectors
against $20{,}000$ database vectors (Fig.~\ref{fig:pucs_estimate_accuracy_correlation} and ~\ref{fig:pucs_mae_chemical_dataset}). 

\textbf{ChEMBL}. The raw molecular structures were acquired directly from the  ChEMBL database (Release 33)~\cite{gaulton2012chembl}. From this repository, a random sample of 200,000 active drug-like compound SMILES strings was extracted; the first 180,000 form the database and 3,000 of the remaining 20,000 serve as queries. Using the RDKit cheminformatics library~\cite{rdkit} via the MorganFingerprintGenerator, each SMILES representation was converted into a 2048-dimensional Extended Connectivity Fingerprint (ECFP4, radius 2)~\cite{rogers2010extended} binary vector, where each bit indicates the presence or absence of a specific structural molecular subgroup. For binary fingerprints, $J_{\text{prod}}$ corresponds directly to the Tanimoto similarity coefficient, the standard similarity measure in cheminformatics and computational drug discovery. Results are in Appendix \S~\ref{appendixChEMBL}.

Using the vector datasets, our experiments study the accuracy of sketch-based similarity estimation as well as retrieval performance. We compare PUCS with existing weighted MinHash approaches and evaluate similarity estimation using mean absolute error (MAE) and correlation with the true similarity. We also examine how performance varies with signature length and measure recall in approximate nearest neighbor search (ANN). We integrated PUCS-based MinHash as a filter for shape similarity search. These experiments demonstrate the effectiveness of PUCS for estimating Product Jaccard similarity and supporting large-scale shape similarity search. In all experiments, $\mathrm{id}(X)$ is the vector's database ID rather than a content hash. For distinct vectors the two behave identically; an exact duplicate stored under two IDs collides with probability $\Jprod(X,X)$ rather than $1$ (Section~\ref{sec:lsh}).

\begin{table}[tbp]
    \centering
    \caption{Dataset Statistics.}
    \label{tab:sparsity}
    \begin{tabular}{lccc}
        \toprule
        Data & Zeros & Non-zeros/vector & Mean non-zero \\
        \midrule
        ChEMBL     & 97.7\% & 47   & 1 (binary) \\
        SureChEMBL & 98.1\% & 39   & 0.24 \\
        ZINC       & 96.9\% & 63   & 0.17 \\
        \bottomrule
    \end{tabular}
\end{table}

\begin{table}[tbp]
\caption{Quadtree vector representation of polygon datasets.}
\label{tab:datasets}
\centering
\begin{tabular}{l|c|c|c}
\toprule
Polygon Dataset & \# Polygons &  Small Dim & Large Dim\\
\midrule
    Cemetery & 147k & 244 & 1144 \\
    Parks & 594k & 274 & 1102 \\
    Sports & 643k & 238 & 1084 \\
    Lakes & 1.3M & 286 & 1102 \\
\bottomrule
\end{tabular}
\end{table}

\subsection{PUCS Estimation Accuracy using Geospatial vectors}
\begin{figure}[t]
    \centering
    \begin{subfigure}{0.48\linewidth}
        \centering
        \includegraphics[width=\linewidth]{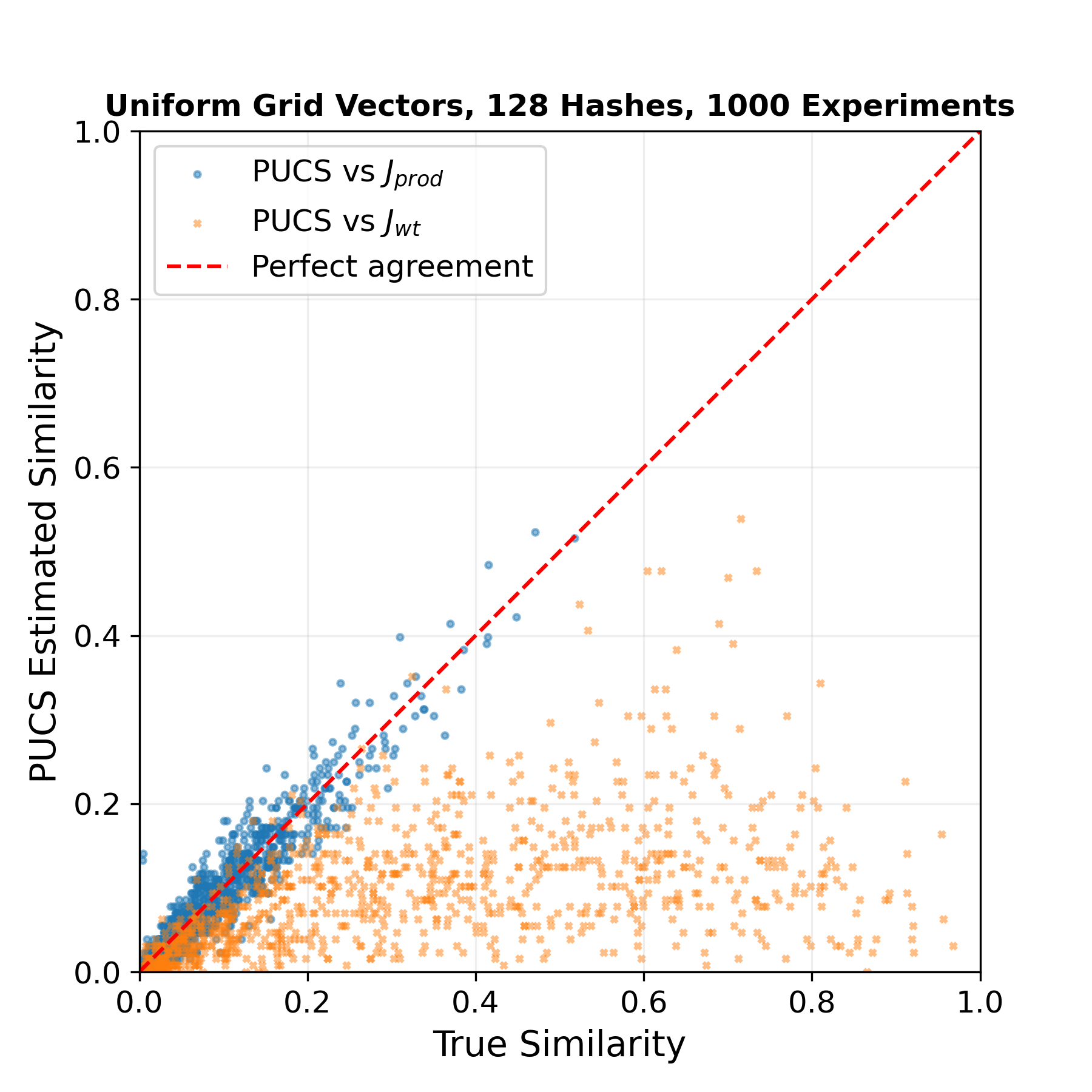}
        \caption{Approximation of PUCS minhash for the similarity definitions $J_{\mathrm{prod}}$ and $J_{\mathrm{wt}}$ with $30\times30$ uniform grid vectors.}
        \label{fig:pucs_hash_scatter}
    \end{subfigure}
    \hfill
    \begin{subfigure}{0.48\linewidth}
        \centering
        \includegraphics[width=\linewidth]{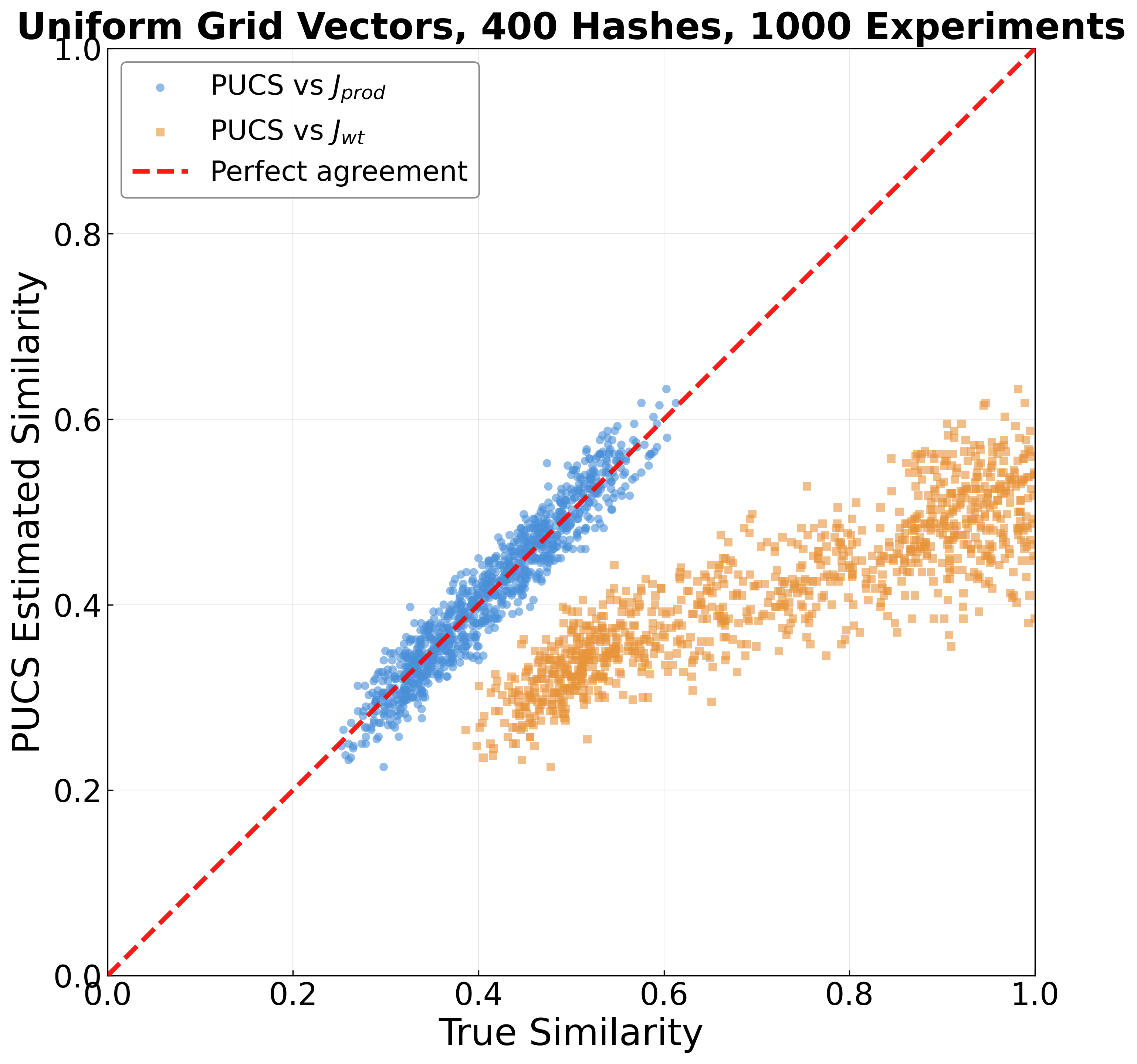}
        \caption{Approximation of PUCS minhash for the similarity definitions $J_{\mathrm{prod}}$ and $J_{\mathrm{wt}}$ with randomly generated vectors.}
        \label{fig:pucs_random_analysis}
    \end{subfigure}
     \caption{PUCS minhash estimation w.r.t. true similarity given by $J_{\mathrm{prod}}$ and $J_{\mathrm{wt}}$.}
    \label{fig:pucs_plots}
\end{figure}

We check whether PUCS estimates track $J_{\mathrm{prod}}$ or $\Jwt$. Figure~\ref{fig:pucs_hash_scatter} shows the results on the \emph{Cemetery} dataset, while Figure~\ref{fig:pucs_random_analysis} presents results on randomly generated data. In both cases, we compare how PUCS minhash similarity estimates $J_{\mathrm{wt}}$ versus $J_{\mathrm{prod}}$ with weighted vectors. The PUCS estimated similarity shows a strong linear relationship with $J_{\mathrm{prod}}$, with most points concentrated near the perfect agreement line, indicating low estimation bias and variance. In contrast, the relationship between  PUCS estimated similarity and $J_{\mathrm{wt}}$ is substantially weaker, with large dispersion and systematic underestimation at moderate to high similarity values. These empirical results are consistent with our theoretical result that the PUCS hash collision probability equals $J_{\mathrm{prod}}$.

\begin{figure}[t]
    \centering
    \includegraphics[width=\linewidth]{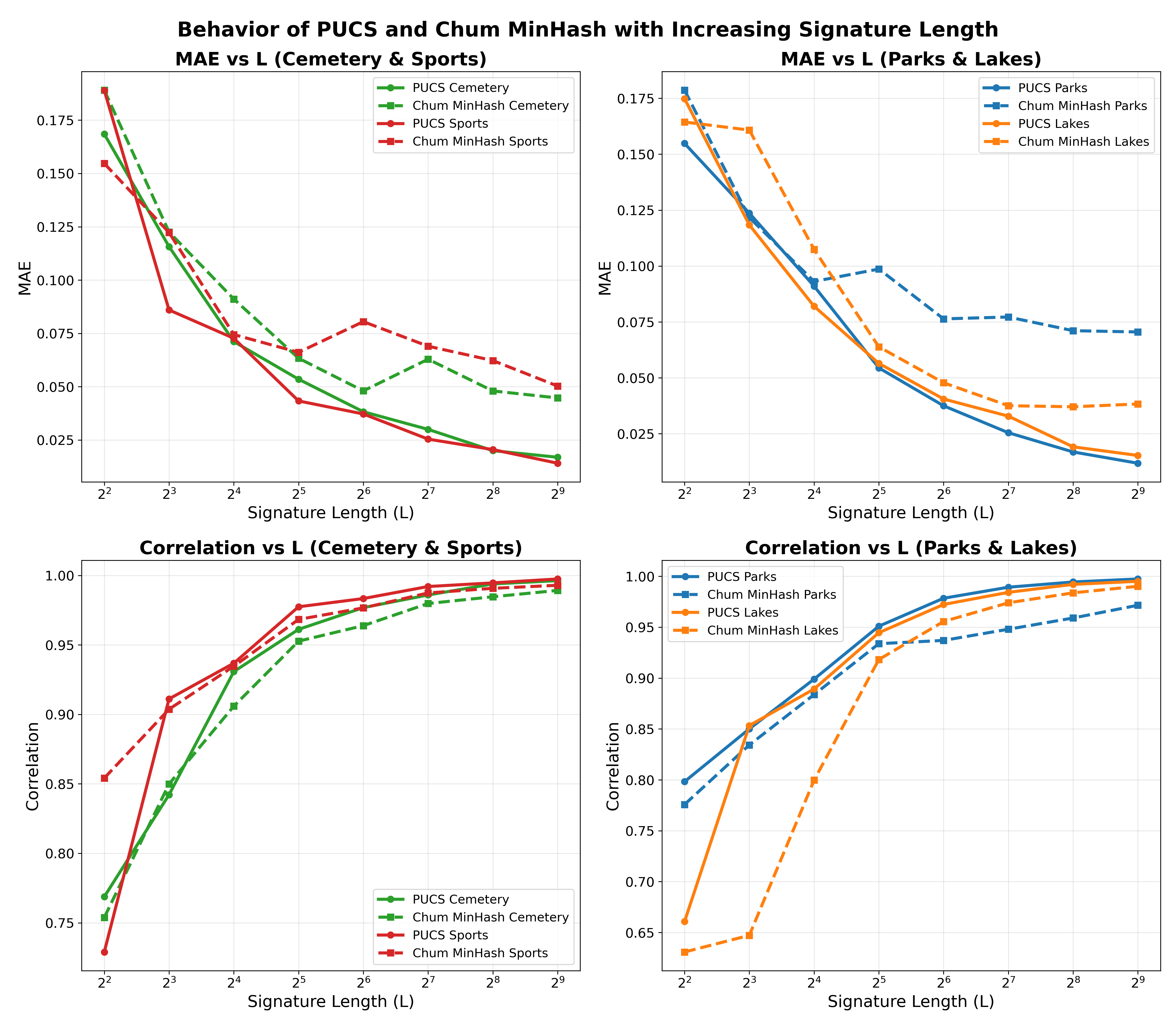}
    \caption{Comparison of PUCS and Chum MinHash similarity estimation as a function of MinHash signature length $L \in \{2^2,\dots,2^9\}$ across four polygon datasets. The top row shows Mean Absolute Error (MAE) and the bottom row shows correlation between estimated similarities and the true $J_{\mathrm{prod}}$.}
    \label{fig:pucs_chum_metrics}
\end{figure}

To further evaluate the estimation accuracy of PUCS for $J_{\mathrm{prod}}$, we randomly sample $10^4$ vector pairs from each dataset in Table~\ref{tab:datasets} (without replacement). For each pair, we compute the true $J_{\mathrm{prod}}$ similarity and the estimated hash similarity using PUCS (calculated as the fraction of agreeing hash values). We generate hash signatures of lengths $L \in \{ 4, 8, 16, 32, 64, 128, 256, 512 \}$ and evaluate Mean Absolute error (MAE) and correlation metrics as functions of $L$. For comparison, we evaluate Chum's algorithm \cite{chum2008near} (also used in ~\cite{moultonProbMinHash2018} to estimate Probability Jaccard) on the same sampled pairs. In this method, an exponential random variable scaled by each feature’s weight and returns the index of the feature with the smallest sample. We refer to the algorithm as Chum MinHash subsequently. Figure~\ref{fig:pucs_chum_metrics} shows the performance differences between PUCS and Chum's MinHash across all datasets.

MAE decreases toward zero as $L$ increases, indicating that PUCS closely estimates the actual $J_{\mathrm{prod}}$. Correlation further demonstrates a monotonic improvement in linear agreement between estimated PUCS hash similarity and actual $J_{\mathrm{prod}}$ similarity. Convergence behavior for PUCS is consistent across datasets, although the rate of improvement varies slightly with dataset sparsity and similarity distribution.

We observe that PUCS MAE appears to converge faster than Chum MinHash for the datasets considered, as shown in Figure~\ref{fig:pucs_chum_metrics} to estimate true $J_{\mathrm{prod}}$. PUCS reaches $\approx$ 0.05 error by $L$ = 64, while Chum MinHash reaches similar values only after larger $L$ values. Therefore, we can conclude that PUCS has better absolute estimation accuracy compared to Chum's MinHash for the datasets considered.

On the Parks dataset, the difference between the PUCS and Chum's MinHash is particularly pronounced. At the largest signature length $L=512$, PUCS achieves nearly perfect correlation with the true $J_{\mathrm{prod}}$ similarity $\approx{0.99}$, whereas Chum MinHash reaches only about $0.97$. The two point gap indicates that even with long signatures, Chum MinHash does not fully recover the similarity structure induced by $J_{\mathrm{prod}}$, while PUCS closely matches the true similarity ordering.

\subsection{Evaluation using Cheminformatics vectors}
\label{sec:appendixDami}

\begin{figure}[tbp]
    \centering
    \includegraphics[width=0.6\linewidth]{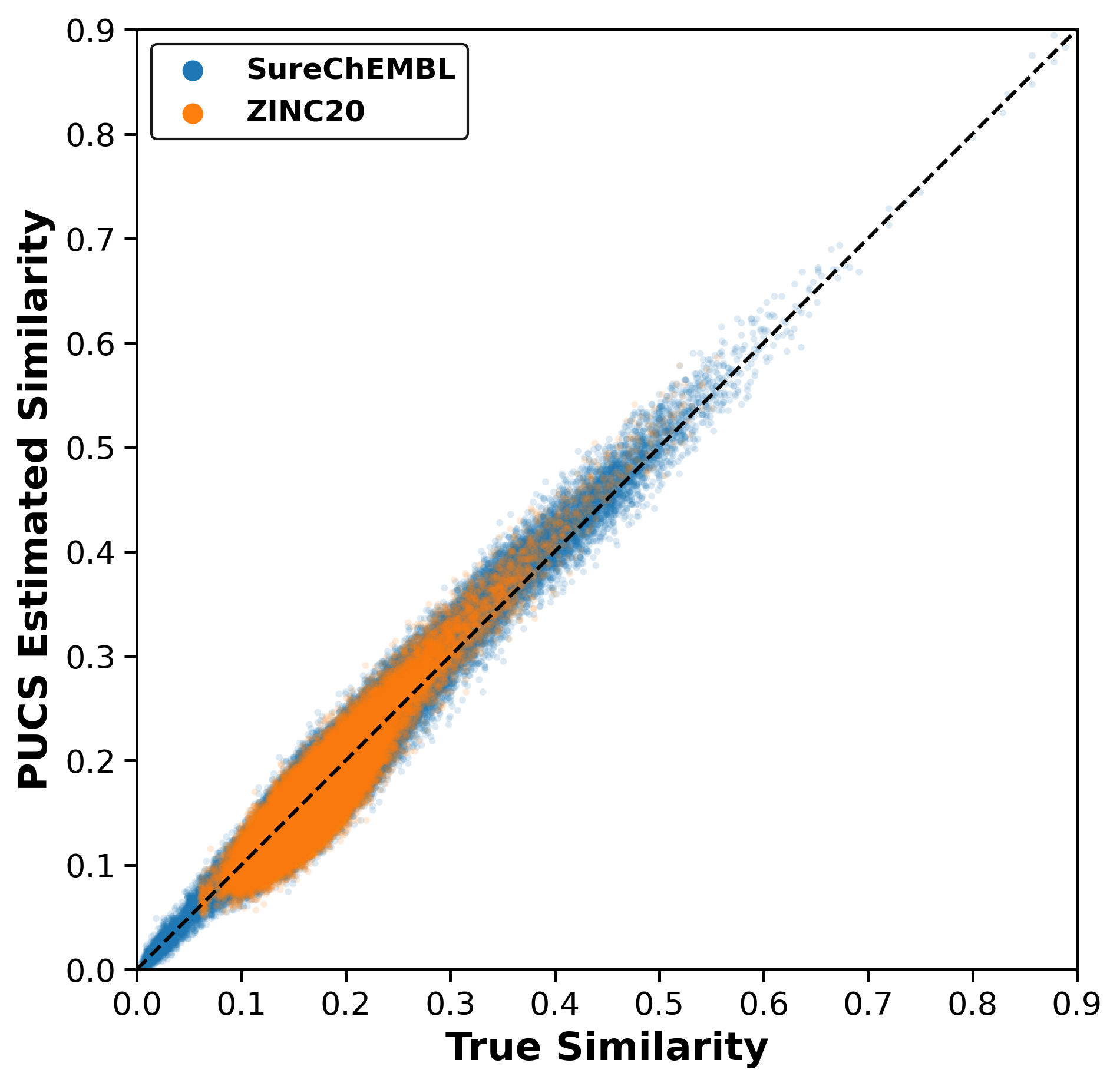}
    \caption{PUCS hash-estimated $\Jprod$ similarity against true $\Jprod$
        similarity for both datasets (SureChEMBL, blue; ZINC20, orange),
        over $3{,}000$ query vectors at $L=512$ hash functions.}
    \label{fig:pucs_estimate_accuracy_correlation}
\end{figure}

Figure~\ref{fig:pucs_estimate_accuracy_correlation} plots, for every query, its top-10
and top-100 nearest-neighbor pairs at $L=512$ hash functions, with each pair's true
$\Jprod$ similarity on the $x$-axis and PUCS's hash-based $\Jprod$ estimate on the
$y$-axis. For both SureChEMBL (blue) and ZINC20 (orange), the estimates lie tightly along
the identity line $y=x$ across the entire range, showing that the hash estimate tracks
true $\Jprod$ closely and that this accuracy is consistent across datasets.

\begin{figure}[tbp]
    \centering
    \includegraphics[width=0.7\linewidth]{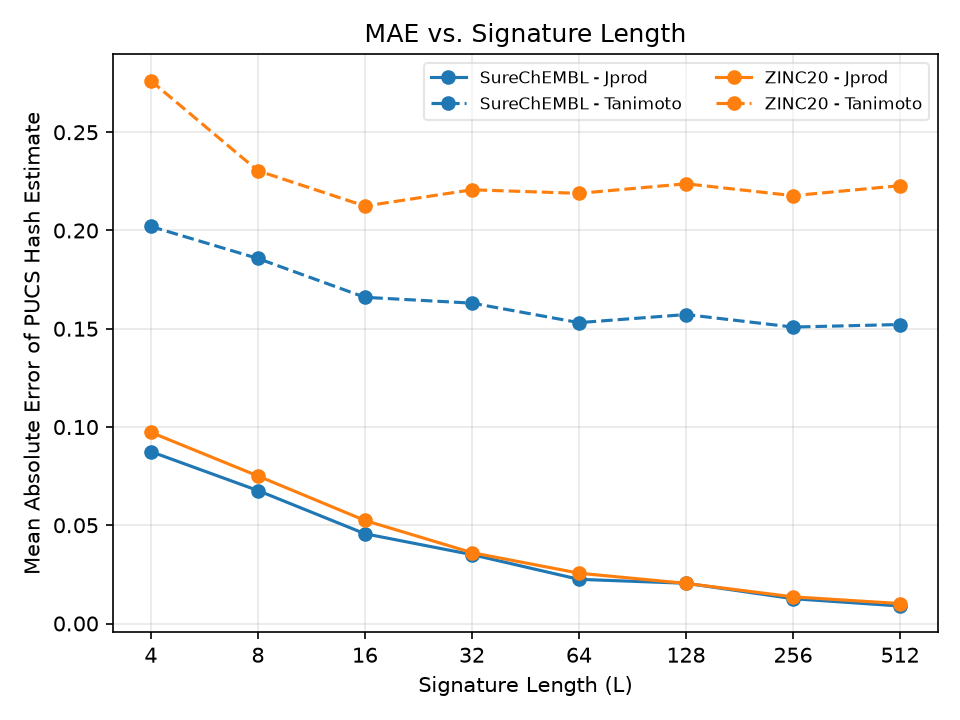}
    \caption{Mean absolute error of the PUCS similarity estimate vs
        signature length $L$ using SureChEMBL and ZINC20.}
    \label{fig:pucs_mae_chemical_dataset}
\end{figure}

Figure~\ref{fig:pucs_mae_chemical_dataset} contrasts $\Jprod$ with Tanimoto ($\Tdot$) as the signature length grows. The $\Jprod$ error (solid) falls monotonically toward zero as $L$ increases,
whereas the Tanimoto error (dashed) drops only briefly and then plateaus, remaining high
on both datasets. This gap is not a dataset-specific quirk but a structural property of
how the hash scheme relates to each measure: because the $\Jprod$ estimate is genuinely
(linearly) related to the true value, additional hash functions merely reduce the noise
around that relationship, so the error keeps falling; the Tanimoto estimate, by contrast,
is systematically biased and decorrelated from the truth over most of the range, so
adding hash functions cannot correct it and the error saturates. Together, these results
provide evidence that PUCS is a reliable $\Jprod$ estimator on both datasets. 

\subsection{Run-time Comparison of MinHashing}
Table~\ref{tab:results} shows the hashing times with a uniform setup (one thread, signature length L=512). PUCS remains 1.43–1.54$\times$ faster than Consistent Weighted Sampling (CWS)~\cite{ioffe2010improved}. CWS, however, estimates $\Jwt$ and overestimates $\Jprod$ by $0.17$--$0.27$ on near-neighbor pairs (Appendix~\ref{app:cws}). Chum is faster than PUCS, by 14–29\% on the molecular sets.

\begin{table}[tbp]
    \centering
    \caption{Run-time (ms/vector) of MinHashing algorithms.}
    \label{tab:results}
    \small
    \begin{tabular}{lccc}
        \toprule
        Data & PUCS & CWS & Chum MinHash \\
        \midrule
        ChEMBL     & 0.81 & 1.25 & 0.71 \\
        SureChEMBL & 0.81 & 1.16 & 0.66 \\
        ZINC       & 0.88 & 1.32 & 0.68 \\
        \bottomrule
    \end{tabular}
\end{table}

\subsection{Top-$K$ ANN System using PUCS Filter}

To show the effectiveness of PUCS, we designed a filter-and-refine system where similarity-preserving minhashes generated by PUCS are used to build a locality-sensitive hash tables using AND-OR amplification technique. We refer to the system as PUCS-LSH. For a top-K query, our PUCS filter returns matching signatures for candidates from hash table lookups which get further refined using exact $\Jprod$ computation on the candidate vectors.

\begin{table}[ht]
  \centering
  \caption{Quadtree vectors for Top-K experiments.}
  \label{tab:topKdatasets}
  \setlength{\tabcolsep}{4pt}      %
  \renewcommand{\arraystretch}{0.95}
  \footnotesize                    %
  \begin{tabular}{lrr}
    \toprule
    Dataset      & Vector dim. & Input vectors \\
    \midrule
    Cemetery     & 1{,}777 & 149K  \\
    Urban Areas  & 3{,}559 & 11.8K \\
    Land Wyoming & 6{,}691 & 106K  \\
    \bottomrule
  \end{tabular}
\end{table}

\begin{table}[ht]
\centering
\normalsize
\renewcommand{\arraystretch}{1.0}
\caption{PUCS-LSH Performance across polygon vectors. $r$: number of hash maps (bands). $m$: hash length per hash map.}
\label{tab:pucsANN_comparison}
\setlength{\tabcolsep}{1.2pt}

\resizebox{\columnwidth}{!}{%
\begin{tabular}{|l|c|c|cccccc|c|}
\hline
\textbf{Dataset} &
\textbf{$r$} &
\textbf{$m$} &
\multicolumn{6}{c|}{\textbf{PUCS}} &
\textbf{BF} \\
\cline{4-9}

& & &
\textbf{Recall} &
\textbf{Recall} &
\textbf{Hashing} &
\textbf{Total} &
\textbf{Speedup} &
\textbf{Pruning} &
\textbf{Time} \\

& & &
\textbf{@10} &
\textbf{@100} &
\textbf{time (s)} &
\textbf{time (s)} &
&
\textbf{(\%)} &
\textbf{(s)} \\
\hline

Urban Areas
& 2 & 3
& 0.759
& 0.63
& 1.41
& 3.483
& 2.94
& 87.26
& 10.248 \\
\hline

Urban Areas
& 3 & 3
& 0.874
& 0.773
& 2.72
& 5.460
& 1.89
& 81.50
& 10.339 \\
\hline

Cemetery
& 3 & 3
& 0.970
& 0.944
& 2.08
& 23.287
& 4.92
& 82.96
& 114.523 \\
\hline

Cemetery
& 3 & 5
& 0.917
& 0.856
& 2.78
& 18.970
& 5.98
& 89.61
& 113.522 \\
\hline

Land Wyoming
& 3 & 3
& 0.859
& 0.800
& 5.60
& 70.280
& 4.70
& 85.08
& 330.318 \\
\hline

Land Wyoming
& 3 & 5
& 0.661
& 0.550
& 6.15
& 25.533
& 12.95
& 97.26
& 330.890 \\
\hline

\end{tabular}%
}
\end{table}

Table~\ref{tab:pucsANN_comparison} reports the accuracy and efficiency of our proposed top-K ANN system
against brute-force (BF) search across the three datasets described in Table~\ref{tab:topKdatasets}. PUCS-LSH achieves high
recall while examining only a small fraction of the candidate pairs: at
$r{=}3, m{=}3$ it attains Recall@10 of $0.970$ on Cemetery and $0.859$ on Land
Wyoming, corresponding to $4.92\times$ and $4.70\times$ speedups over BF, with
$82.96\%$ and $85.08\%$ of comparisons pruned by the MinHash filter. Because
pruning grows with the hash length $m$, increasing $m$ from $3$ to $5$ raises
the speedup substantially---from $4.70\times$ to $12.95\times$ on Land Wyoming
($97.26\%$ pruned)---at the cost of some recall, which is the expected
speed--recall trade-off of LSH banding. Across all
configurations PUCS preserves competitive recall while reducing query time by
$1.89\times$ to $12.95\times$, with the largest gains on Land Wyoming, the dataset with the highest dimension and the largest brute-force cost, indicating that the benefit of MinHash-based filtering grows with the cost of exact search.

\begin{table}[ht]
\centering
\caption{Performance Comparison of PUCS Filter vs. Brute-Force  Search for Top-$K$ ANN Search. Throughput (QPS) for PUCS includes both MinHashing and exact refinement time.}
\label{tab:pucs_performance}
\small
\begin{tabular}{@{}llccc@{}}
\toprule
\textbf{Dataset} & \textbf{Method} & \textbf{Recall Range} & \textbf{QPS} & \textbf{Speedup} \\ \midrule
\multirow{2}{*}{\textbf{Sports}} & Brute-Force & 1.00 & 9.0 & $1.0\times$ \\
 & \textbf{PUCS} & \textbf{0.82 -- 0.89} & \textbf{67 -- 128} & \textbf{7.4$\times$ -- 14.2$\times$} \\ 
\midrule
\multirow{2}{*}{\textbf{Parks}} & Brute-Force & 1.00 & 10.6 & $1.0\times$ \\
 & \textbf{PUCS} & \textbf{0.70 -- 0.85} & \textbf{52 -- 103} & \textbf{4.9$\times$ -- 9.7$\times$} \\ 
\bottomrule
\end{tabular}
\end{table}

Table~\ref{tab:pucs_performance} shows the top-10 (K=10) query throughput improvement made possible by our practical PUCS MinHash filter for shape similarity search when compared to the exact search algorithm which compares the query to every input shape.

\begin{table}[htbp]
\centering
\caption{Recall comparison with FAISS-LSH. Ground truth computed using $J_{\text{prod}}$. For FAISS, we report results across all tested hash lengths, $nbits \in \{256, 512, 1024\}$, showing recall improving with longer signatures at the cost of increased build and search time.}
\resizebox{\columnwidth}{!}{%
\begin{tabular}{l|cc|cc|cc}
\toprule
\multirow{2}{*}{Method} & \multicolumn{2}{c|}{Cemetery} & \multicolumn{2}{c|}{Urban Areas} & \multicolumn{2}{c}{Land Wyoming} \\
\cmidrule(lr){2-3} \cmidrule(lr){4-5} \cmidrule(lr){6-7}
 & R@10 & R@100 & R@10 & R@100 & R@10 & R@100 \\
\midrule
FAISS-LSH ($nbits{=}256$)  & 0.40 & 0.49 & 0.45 & 0.58 & 0.34 & 0.44 \\
FAISS-LSH ($nbits{=}512$)  & 0.53 & 0.62 & 0.57 & 0.68 & 0.47 & 0.56 \\
FAISS-LSH ($nbits{=}1024$) & 0.64 & 0.72 & 0.67 & 0.77 & 0.60 & 0.68 \\
\midrule
\textbf{PUCS-LSH (r=3, m=3)} & \textbf{0.97} & \textbf{0.94} & \textbf{0.87} & \textbf{0.77} & \textbf{0.86} & \textbf{0.80} \\
\bottomrule
\end{tabular}%
}
\label{tab:vector-ann-comparison}
\end{table}

\subsection{Comparison with FAISS-LSH}
We compare against FAISS-LSH (\texttt{faiss.IndexLSH}), which encodes
vectors into $nbits$-bit codes by random-hyperplane projections and ranks
candidates by Hamming distance; larger $nbits$ raises recall and memory
but lowers QPS. PUCS-LSH uses banding to generate candidates and refines
them with exact $\Jprod$ (configurations from Table~\ref{tab:pucsANN_comparison}).

Table~\ref{tab:vector-ann-comparison} shows that PUCS-LSH reaches much
higher recall on all three datasets. Even at $nbits=1024$, FAISS-LSH
attains Recall@10 of only 0.64, 0.67 and 0.60 on Cemetery, Urban Areas
and Land Wyoming, whereas PUCS-LSH with $(r,m)=(3,3)$ reaches 0.97, 0.87
and 0.86. The gap reflects the similarity each hash family targets:
random-hyperplane hashing captures angle and ignores vector magnitude,
whereas $\Jprod$ is scale-sensitive and PUCS collides with probability
exactly $\Jprod$, the ground-truth similarity.

\section{Conclusion}
We introduced \emph{Product--Union Consistent Sampling} (PUCS), the first
MinHash-style sketch for the Product Jaccard index $J_{\mathrm{prod}}$. By modeling
each vector element as a Poisson race whose arrivals are thinned by the
element's magnitude, PUCS extends MinHash from binary sets to fractional vectors
while preserving the defining locality-sensitive property: we proved that its
collision probability equals $J_{\mathrm{prod}}$ exactly,
$\Pr[h(A){=}h(B)] = J_{\mathrm{prod}}(A,B)$ for all distinct $A,B \in [0,1]^d$, and that
the construction reduces to classical MinHash on binary inputs. We further
showed that $1-J_{\mathrm{prod}}$ satisfies the triangle inequality, so pivot-based
pruning remains exact, although it is not a metric on fractional vectors. Standard weighted MinHash,
by contrast, estimates $J_{\mathrm{wt}}$ and cannot recover $J_{\mathrm{prod}}$.

Empirically, across geospatial polygon vectors and cheminformatics fingerprints, PUCS produced low-error estimates of $J_{\mathrm{prod}}$ and reached a
target accuracy at shorter signature lengths than existing weighted MinHash
baselines on lower-dimensional data, with the gap narrowing as dimensionality
grows. Integrated into a filter-and-refine ANN system, PUCS pruned the large
majority of candidate comparisons and delivered substantial query speedups while
retaining high recall. These results establish $J_{\mathrm{prod}}$ as a practical, hashable similarity
for real-valued data and the Poisson race as its natural algorithmic
counterpart, just as the minimum of uniforms is for classical Jaccard. A natural
next step is to integrate PUCS signatures with graph-based indexes for
billion-scale retrieval. %

Beyond hashing, the dot-product form of $J_{\mathrm{prod}}$ maps onto dense matrix multiplication, letting the exact refinement step exploit BLAS and GPU tensor cores. In our evaluation, the tensor-core implementation of $J_{\mathrm{prod}}$ outperforms hand-written CUDA kernels by up to $8.5\times$, while its BLAS/SIMD variant is consistently $1.2\times$--$1.7\times$ faster than $J_{\mathrm{wt}}$ on the CPU (detailed results in the extended version).

\paragraph{Limitations.}
PUCS applies to vectors in $[0,1]^d$ whose entries can be read as occupancies or
probabilities. Unlike $J_{\mathrm{wt}}$, $J_{\mathrm{prod}}$ is not scale-invariant, so
general non-negative weights must first be normalized, and the normalization changes
the similarity. The hashing cost grows with the support size and with $1/X_{\max}$
(Proposition~\ref{prop:runtime}): Chum MinHash, which targets a different
similarity, hashes faster.
Because $J_{\mathrm{prod}}(x,x)<1$ for fractional $x$, the attainable similarities and
the LSH thresholds depend on the data (Section~\ref{sec:lsh}). When the database
vectors have nearly equal $L_1$ norms, $J_{\mathrm{prod}}$ is an increasing function of
the inner product, and inner-product search with exact reranking is a strong
alternative to PUCS-LSH. Finally, as a proxy for polygon IoU, $J_{\mathrm{prod}}$ has a
smaller worst-case error than $J_{\mathrm{wt}}$ (Lemma~\ref{lem:iou_bounds}), but
$J_{\mathrm{wt}}$ can be closer on average.

\textbf{Acknowledgment}. We thank Tanvi Purwar for assistance with the experiments in the early stages of this work.
\bibliographystyle{ACM-Reference-Format}
\bibliography{references}


\begin{thebibliography}{42}


\ifx \showCODEN    \undefined \def \showCODEN     #1{\unskip}     \fi
\ifx \showISBNx    \undefined \def \showISBNx     #1{\unskip}     \fi
\ifx \showISBNxiii \undefined \def \showISBNxiii  #1{\unskip}     \fi
\ifx \showISSN     \undefined \def \showISSN      #1{\unskip}     \fi
\ifx \showLCCN     \undefined \def \showLCCN      #1{\unskip}     \fi
\ifx \shownote     \undefined \def \shownote      #1{#1}          \fi
\ifx \showarticletitle \undefined \def \showarticletitle #1{#1}   \fi
\ifx \showURL      \undefined \def \showURL       {\relax}        \fi
\providecommand\bibfield[2]{#2}
\providecommand\bibinfo[2]{#2}
\providecommand\natexlab[1]{#1}
\providecommand\showeprint[2][]{arXiv:#2}

\bibitem[Astefanoaei et~al\mbox{.}(2018)]%
        {10.1145/3274895.3274943}
\bibfield{author}{\bibinfo{person}{Maria Astefanoaei}, \bibinfo{person}{Paul
  Cesaretti}, \bibinfo{person}{Panagiota Katsikouli}, \bibinfo{person}{Mayank
  Goswami}, {and} \bibinfo{person}{Rik Sarkar}.}
  \bibinfo{year}{2018}\natexlab{}.
\newblock \showarticletitle{Multi-resolution sketches and locality sensitive
  hashing for fast trajectory processing}. In
  \bibinfo{booktitle}{\emph{Proceedings of the 26th ACM SIGSPATIAL
  International Conference on Advances in Geographic Information Systems}}
  (Seattle, Washington) \emph{(\bibinfo{series}{SIGSPATIAL '18})}.
  \bibinfo{publisher}{Association for Computing Machinery},
  \bibinfo{address}{New York, NY, USA}, \bibinfo{pages}{279–288}.
\newblock
\showISBNx{9781450358897}
\href{https://doi.org/10.1145/3274895.3274943}{doi:\nolinkurl{10.1145/3274895.3274943}}


\bibitem[Azevedo et~al\mbox{.}(2005)]%
        {azevedo2005estimating}
\bibfield{author}{\bibinfo{person}{Leonardo~Guerreiro Azevedo},
  \bibinfo{person}{Geraldo Zimbr{\~a}o}, \bibinfo{person}{Jano~Moreira de
  Souza}, {and} \bibinfo{person}{Ralf~Hartmut G{\"u}ting}.}
  \bibinfo{year}{2005}\natexlab{}.
\newblock \showarticletitle{Estimating the overlapping area of polygon join}.
  In \bibinfo{booktitle}{\emph{International Symposium on Spatial and Temporal
  Databases}}. Springer, \bibinfo{pages}{91--108}.
\newblock


\bibitem[Bag et~al\mbox{.}(2019)]%
        {bag2019efficient}
\bibfield{author}{\bibinfo{person}{Sujoy Bag}, \bibinfo{person}{Sri~Krishna
  Kumar}, {and} \bibinfo{person}{Manoj~Kumar Tiwari}.}
  \bibinfo{year}{2019}\natexlab{}.
\newblock \showarticletitle{An efficient recommendation generation using
  relevant Jaccard similarity}.
\newblock \bibinfo{journal}{\emph{Information Sciences}}  \bibinfo{volume}{483}
  (\bibinfo{year}{2019}), \bibinfo{pages}{53--64}.
\newblock


\bibitem[Bessa et~al\mbox{.}(2023)]%
        {bessa2023weighted}
\bibfield{author}{\bibinfo{person}{Aline Bessa}, \bibinfo{person}{Majid
  Daliri}, \bibinfo{person}{Juliana Freire}, \bibinfo{person}{Cameron Musco},
  \bibinfo{person}{Christopher Musco}, \bibinfo{person}{A{\'e}cio Santos},
  {and} \bibinfo{person}{Haoxiang Zhang}.} \bibinfo{year}{2023}\natexlab{}.
\newblock \showarticletitle{Weighted Minwise Hashing Beats Linear Sketching for
  Inner Product Estimation}. In \bibinfo{booktitle}{\emph{Proceedings of the
  42nd ACM SIGMOD-SIGACT-SIGAI Symposium on Principles of Database Systems}}.
  \bibinfo{pages}{169--181}.
\newblock


\bibitem[Broder(1997)]%
        {broder1997resemblance}
\bibfield{author}{\bibinfo{person}{Andrei~Z. Broder}.}
  \bibinfo{year}{1997}\natexlab{}.
\newblock \showarticletitle{On the resemblance and containment of documents}.
  In \bibinfo{booktitle}{\emph{Proceedings of Compression and Complexity of
  SEQUENCES 1997}}. \bibinfo{publisher}{IEEE}, \bibinfo{pages}{21--29}.
\newblock


\bibitem[Charikar et~al\mbox{.}(2002)]%
        {charikar2002finding}
\bibfield{author}{\bibinfo{person}{Moses Charikar}, \bibinfo{person}{Kevin
  Chen}, {and} \bibinfo{person}{Martin Farach-Colton}.}
  \bibinfo{year}{2002}\natexlab{}.
\newblock \showarticletitle{Finding Frequent Items in Data Streams}. In
  \bibinfo{booktitle}{\emph{International Colloquium on Automata, Languages,
  and Programming}}. \bibinfo{publisher}{Springer}, \bibinfo{pages}{693--703}.
\newblock


\bibitem[Charikar(2002)]%
        {charikar2002similarity}
\bibfield{author}{\bibinfo{person}{Moses~S Charikar}.}
  \bibinfo{year}{2002}\natexlab{}.
\newblock \showarticletitle{Similarity estimation techniques from rounding
  algorithms}. In \bibinfo{booktitle}{\emph{Proceedings of the thiry-fourth
  annual ACM symposium on Theory of computing}}. \bibinfo{pages}{380--388}.
\newblock


\bibitem[Christiani(2020)]%
        {christiani2020dartminhash}
\bibfield{author}{\bibinfo{person}{Tobias Christiani}.}
  \bibinfo{year}{2020}\natexlab{}.
\newblock \showarticletitle{DartMinHash: Fast Sketching for Weighted Sets}.
\newblock \bibinfo{journal}{\emph{arXiv preprint arXiv:2005.11547}}
  (\bibinfo{year}{2020}).
\newblock


\bibitem[Chum et~al\mbox{.}(2008)]%
        {chum2008near}
\bibfield{author}{\bibinfo{person}{Ondrej Chum}, \bibinfo{person}{James
  Philbin}, \bibinfo{person}{Andrew Zisserman}, {et~al\mbox{.}}}
  \bibinfo{year}{2008}\natexlab{}.
\newblock \showarticletitle{Near duplicate image detection: Min-hash and TF-IDF
  weighting.}. In \bibinfo{booktitle}{\emph{Bmvc}}, Vol.~\bibinfo{volume}{810}.
  \bibinfo{pages}{812--815}.
\newblock


\bibitem[Chung et~al\mbox{.}(2019)]%
        {bmc2019Jprod}
\bibfield{author}{\bibinfo{person}{Neo~Christopher Chung},
  \bibinfo{person}{B{\l}a{\.Z}ej Miasojedow}, \bibinfo{person}{Micha{\l}
  Startek}, {and} \bibinfo{person}{Anna Gambin}.}
  \bibinfo{year}{2019}\natexlab{}.
\newblock \showarticletitle{Jaccard/Tanimoto similarity test and estimation
  methods for biological presence-absence data}.
\newblock \bibinfo{journal}{\emph{BMC bioinformatics}} \bibinfo{volume}{20},
  \bibinfo{number}{Suppl 15} (\bibinfo{year}{2019}), \bibinfo{pages}{644}.
\newblock


\bibitem[Daliri et~al\mbox{.}(2024)]%
        {daliri2024sampling}
\bibfield{author}{\bibinfo{person}{Majid Daliri}, \bibinfo{person}{Juliana
  Freire}, \bibinfo{person}{Christopher Musco}, \bibinfo{person}{A{\'e}cio
  Santos}, {and} \bibinfo{person}{Haoxiang Zhang}.}
  \bibinfo{year}{2024}\natexlab{}.
\newblock \showarticletitle{Sampling Methods for Inner Product Sketching}.
\newblock \bibinfo{journal}{\emph{Proceedings of the VLDB Endowment}}
  \bibinfo{volume}{17}, \bibinfo{number}{9} (\bibinfo{year}{2024}),
  \bibinfo{pages}{2185--2197}.
\newblock
\href{https://doi.org/10.14778/3665844.3665850}{doi:\nolinkurl{10.14778/3665844.3665850}}


\bibitem[Duffield et~al\mbox{.}(2007)]%
        {duffield2007priority}
\bibfield{author}{\bibinfo{person}{Nick Duffield}, \bibinfo{person}{Carsten
  Lund}, {and} \bibinfo{person}{Mikkel Thorup}.}
  \bibinfo{year}{2007}\natexlab{}.
\newblock \showarticletitle{Priority Sampling for Estimation of Arbitrary
  Subset Sums}.
\newblock \bibinfo{journal}{\emph{J. ACM}} \bibinfo{volume}{54},
  \bibinfo{number}{6}, Article \bibinfo{articleno}{32} (\bibinfo{year}{2007}).
\newblock


\bibitem[Ertl(2018)]%
        {ertl2018bagminhash}
\bibfield{author}{\bibinfo{person}{Otmar Ertl}.}
  \bibinfo{year}{2018}\natexlab{}.
\newblock \showarticletitle{BagMinHash -- Minwise Hashing Algorithm for
  Weighted Sets}. In \bibinfo{booktitle}{\emph{Proceedings of the 24th ACM
  SIGKDD International Conference on Knowledge Discovery \& Data Mining}}.
  \bibinfo{pages}{1368--1377}.
\newblock


\bibitem[Ertl(2020)]%
        {Ertl_2020}
\bibfield{author}{\bibinfo{person}{Otmar Ertl}.}
  \bibinfo{year}{2020}\natexlab{}.
\newblock \showarticletitle{ProbMinHash – A Class of Locality-Sensitive Hash
  Algorithms for the (Probability) Jaccard Similarity}.
\newblock \bibinfo{journal}{\emph{IEEE Transactions on Knowledge and Data
  Engineering}} (\bibinfo{year}{2020}), \bibinfo{pages}{1–1}.
\newblock
\showISSN{2326-3865}
\href{https://doi.org/10.1109/tkde.2020.3021176}{doi:\nolinkurl{10.1109/tkde.2020.3021176}}


\bibitem[Gaulton et~al\mbox{.}(2012)]%
        {gaulton2012chembl}
\bibfield{author}{\bibinfo{person}{Anna Gaulton}, \bibinfo{person}{Louisa~J
  Bellis}, \bibinfo{person}{A~Patricia Bento}, \bibinfo{person}{Jon Chambers},
  \bibinfo{person}{Mark Davies}, \bibinfo{person}{Anne Hersey},
  \bibinfo{person}{Yvonne Light}, \bibinfo{person}{Shaun McGlinchey},
  \bibinfo{person}{David Michalovich}, \bibinfo{person}{Bissan Al-Lazikani},
  {et~al\mbox{.}}} \bibinfo{year}{2012}\natexlab{}.
\newblock \showarticletitle{ChEMBL: a large-scale bioactivity database for drug
  discovery}.
\newblock \bibinfo{journal}{\emph{Nucleic acids research}}
  \bibinfo{volume}{40}, \bibinfo{number}{D1} (\bibinfo{year}{2012}),
  \bibinfo{pages}{D1100--D1107}.
\newblock


\bibitem[Ghosh et~al\mbox{.}(2019)]%
        {GVE+19}
\bibfield{author}{\bibinfo{person}{Saheli Ghosh}, \bibinfo{person}{Tin Vu},
  \bibinfo{person}{Mehrad~Amin Eskandari}, {and} \bibinfo{person}{Ahmed
  Eldawy}.} \bibinfo{year}{2019}\natexlab{}.
\newblock \showarticletitle{{UCR-STAR: The UCR Spatio-Temporal Active
  Repository}}.
\newblock \bibinfo{journal}{\emph{SIGSPATIAL Special}} \bibinfo{volume}{11},
  \bibinfo{number}{2} (\bibinfo{date}{Dec.} \bibinfo{year}{2019}),
  \bibinfo{pages}{34–40}.
\newblock
\href{https://doi.org/10.1145/3377000.3377005}{doi:\nolinkurl{10.1145/3377000.3377005}}


\bibitem[Ioffe(2010)]%
        {ioffe2010improved}
\bibfield{author}{\bibinfo{person}{Sergey Ioffe}.}
  \bibinfo{year}{2010}\natexlab{}.
\newblock \showarticletitle{Improved consistent sampling, weighted minhash and
  l1 sketching}. In \bibinfo{booktitle}{\emph{2010 IEEE international
  conference on data mining}}. IEEE, \bibinfo{pages}{246--255}.
\newblock


\bibitem[Irwin et~al\mbox{.}(2020)]%
        {irwin2020zinc20}
\bibfield{author}{\bibinfo{person}{John~J. Irwin}, \bibinfo{person}{Khanh~G.
  Tang}, \bibinfo{person}{Jennifer Young}, \bibinfo{person}{Chinzorig
  Dandarchuluun}, \bibinfo{person}{Benjamin~R. Wong}, \bibinfo{person}{Munkhzul
  Khurelbaatar}, \bibinfo{person}{Yurii~S. Moroz}, \bibinfo{person}{John
  Mayfield}, {and} \bibinfo{person}{Roger~A. Sayle}.}
  \bibinfo{year}{2020}\natexlab{}.
\newblock \showarticletitle{{ZINC20}---A Free Ultralarge-Scale Chemical
  Database for Ligand Discovery}.
\newblock \bibinfo{journal}{\emph{Journal of Chemical Information and
  Modeling}} \bibinfo{volume}{60}, \bibinfo{number}{12} (\bibinfo{year}{2020}),
  \bibinfo{pages}{6065--6073}.
\newblock
\href{https://doi.org/10.1021/acs.jcim.0c00675}{doi:\nolinkurl{10.1021/acs.jcim.0c00675}}


\bibitem[Kingman(1993)]%
        {kingman1993poisson}
\bibfield{author}{\bibinfo{person}{J.~F.~C. Kingman}.}
  \bibinfo{year}{1993}\natexlab{}.
\newblock \bibinfo{booktitle}{\emph{Poisson Processes}}.
  \bibinfo{series}{Oxford Studies in Probability}, Vol.~\bibinfo{volume}{3}.
\newblock \bibinfo{publisher}{Clarendon Press}, \bibinfo{address}{Oxford}.
\newblock


\bibitem[Kryszkiewicz(2021)]%
        {tanimotoNoTriangle2021}
\bibfield{author}{\bibinfo{person}{Marzena Kryszkiewicz}.}
  \bibinfo{year}{2021}\natexlab{}.
\newblock \showarticletitle{Determining Tanimoto Similarity Neighborhoods of
  Real-Valued Vectors by Means of the Triangle Inequality and Bounds on
  Lengths}. In \bibinfo{booktitle}{\emph{International Joint Conference on
  Rough Sets}}. Springer, \bibinfo{pages}{18--34}.
\newblock


\bibitem[Landrum et~al\mbox{.}(2006)]%
        {rdkit}
\bibfield{author}{\bibinfo{person}{Greg Landrum} {et~al\mbox{.}}}
  \bibinfo{year}{2006}\natexlab{}.
\newblock \bibinfo{title}{RDKit: Open-source cheminformatics}.
\newblock
\urldef\tempurl%
\url{https://www.rdkit.org}
\showURL{%
\tempurl}


\bibitem[Li and K{\"o}nig(2010)]%
        {li2010bbit}
\bibfield{author}{\bibinfo{person}{Ping Li} {and}
  \bibinfo{person}{Arnd~Christian K{\"o}nig}.} \bibinfo{year}{2010}\natexlab{}.
\newblock \showarticletitle{b-Bit Minwise Hashing}. In
  \bibinfo{booktitle}{\emph{Proceedings of the 19th International Conference on
  World Wide Web}}. \bibinfo{pages}{671--680}.
\newblock


\bibitem[Liu and Puri(2020)]%
        {liu2020}
\bibfield{author}{\bibinfo{person}{Yiming Liu} {and} \bibinfo{person}{Satish
  Puri}.} \bibinfo{year}{2020}\natexlab{}.
\newblock \showarticletitle{{Efficient filters for geometric intersection
  computations using GPU}}. In \bibinfo{booktitle}{\emph{Proceedings of the
  28th international conference on advances in geographic information
  systems}}. \bibinfo{pages}{487--496}.
\newblock


\bibitem[Liu et~al\mbox{.}(2019)]%
        {liu2019}
\bibfield{author}{\bibinfo{person}{Yiming Liu}, \bibinfo{person}{Jie Yang},
  {and} \bibinfo{person}{Satish Puri}.} \bibinfo{year}{2019}\natexlab{}.
\newblock \showarticletitle{{Hierarchical filter and refinement system over
  large polygonal datasets on CPU-GPU}}. In \bibinfo{booktitle}{\emph{2019 IEEE
  26th International Conference on High Performance Computing, Data, and
  Analytics (HiPC)}}. IEEE, \bibinfo{pages}{141--151}.
\newblock


\bibitem[Mallika~Kankanamalage et~al\mbox{.}(2025)]%
        {buddhiBigData}
\bibfield{author}{\bibinfo{person}{Buddhi~Ashan Mallika~Kankanamalage},
  \bibinfo{person}{Satish Puri}, \bibinfo{person}{Anju Soman},
  \bibinfo{person}{Matthew Schwennesen}, {and} \bibinfo{person}{Sushil~K.
  Prasad}.} \bibinfo{year}{2025}\natexlab{}.
\newblock \showarticletitle{{ShapeToVec: Encoding Polygonal Shapes with Extreme
  Area Variability for Effective Approximate Jaccard Similarity Queries}}. In
  \bibinfo{booktitle}{\emph{13th IEEE International Conference on Big Data}}.
  IEEE, \bibinfo{pages}{10 pages}.
\newblock


\bibitem[Marczewski and Steinhaus(1958)]%
        {marczewski1958certain}
\bibfield{author}{\bibinfo{person}{Edward Marczewski} {and}
  \bibinfo{person}{Hugo Steinhaus}.} \bibinfo{year}{1958}\natexlab{}.
\newblock \showarticletitle{On a certain distance of sets and the corresponding
  distance of functions}. In \bibinfo{booktitle}{\emph{Colloquium
  Mathematicum}}, Vol.~\bibinfo{volume}{6}. Instytut Matematyczny Polskiej
  Akademii Nauk, \bibinfo{pages}{319--327}.
\newblock


\bibitem[Moulton and Jiang(2018)]%
        {moultonProbMinHash2018}
\bibfield{author}{\bibinfo{person}{Ryan Moulton} {and}
  \bibinfo{person}{Yunjiang Jiang}.} \bibinfo{year}{2018}\natexlab{}.
\newblock \showarticletitle{Maximally Consistent Sampling and the Jaccard Index
  of Probability Distributions}. In \bibinfo{booktitle}{\emph{2018 IEEE
  International Conference on Data Mining (ICDM)}}. IEEE,
  \bibinfo{pages}{347--356}.
\newblock


\bibitem[Nowozin(2014)]%
        {softJaccardCVPR2014}
\bibfield{author}{\bibinfo{person}{Sebastian Nowozin}.}
  \bibinfo{year}{2014}\natexlab{}.
\newblock \showarticletitle{Optimal decisions from probabilistic models: the
  intersection-over-union case}. In \bibinfo{booktitle}{\emph{Proceedings of
  the IEEE conference on computer vision and pattern recognition}}.
  \bibinfo{pages}{548--555}.
\newblock


\bibitem[Papadatos et~al\mbox{.}(2016)]%
        {papadatos2016surechembl}
\bibfield{author}{\bibinfo{person}{George Papadatos}, \bibinfo{person}{Mark
  Davies}, \bibinfo{person}{Nathan Dedman}, \bibinfo{person}{Jon Chambers},
  \bibinfo{person}{Anna Gaulton}, \bibinfo{person}{James Siddle},
  \bibinfo{person}{Richard Koks}, \bibinfo{person}{Sean~A. Irvine},
  \bibinfo{person}{Joe Pettersson}, \bibinfo{person}{Nicko Goncharoff},
  \bibinfo{person}{Anne Hersey}, {and} \bibinfo{person}{John~P. Overington}.}
  \bibinfo{year}{2016}\natexlab{}.
\newblock \showarticletitle{{SureChEMBL}: a large-scale, chemically annotated
  patent document database}.
\newblock \bibinfo{journal}{\emph{Nucleic Acids Research}}
  \bibinfo{volume}{44}, \bibinfo{number}{D1} (\bibinfo{year}{2016}),
  \bibinfo{pages}{D1220--D1228}.
\newblock
\href{https://doi.org/10.1093/nar/gkv1253}{doi:\nolinkurl{10.1093/nar/gkv1253}}


\bibitem[Pillai et~al\mbox{.}(2013)]%
        {pillai2013filter}
\bibfield{author}{\bibinfo{person}{Karthik~Ganesan Pillai},
  \bibinfo{person}{Rafal~A Angryk}, {and} \bibinfo{person}{Berkay Aydin}.}
  \bibinfo{year}{2013}\natexlab{}.
\newblock \showarticletitle{A filter-and-refine approach to mine spatiotemporal
  co-occurrences}. In \bibinfo{booktitle}{\emph{Proceedings of the 21st ACM
  SIGSPATIAL International Conference on Advances in Geographic Information
  Systems}}. \bibinfo{pages}{104--113}.
\newblock


\bibitem[Pokharel et~al\mbox{.}(2026)]%
        {prefixFilter}
\bibfield{author}{\bibinfo{person}{Sankalpa Pokharel}, \bibinfo{person}{Alima
  Subedi}, \bibinfo{person}{Elizabeth~Oluwadamilola Durowoju}, {and}
  \bibinfo{person}{Satish Puri}.} \bibinfo{year}{2026}\natexlab{}.
\newblock \showarticletitle{{Parallel Prefix Filter Search for Weighted Jaccard
  Similarity}}. In \bibinfo{booktitle}{\emph{Proceedings of the 55th
  International Conference on Parallel Processing}}. \bibinfo{pages}{802--812}.
\newblock


\bibitem[Rahman and Wang(2016)]%
        {softJaccardLoss2016}
\bibfield{author}{\bibinfo{person}{Md~Atiqur Rahman} {and}
  \bibinfo{person}{Yang Wang}.} \bibinfo{year}{2016}\natexlab{}.
\newblock \showarticletitle{Optimizing intersection-over-union in deep neural
  networks for image segmentation}. In \bibinfo{booktitle}{\emph{International
  symposium on visual computing}}. Springer, \bibinfo{pages}{234--244}.
\newblock


\bibitem[Richardson et~al\mbox{.}(2019)]%
        {jprod2019probabilistic}
\bibfield{author}{\bibinfo{person}{Leif Richardson}, \bibinfo{person}{JiSu
  Bang}, \bibinfo{person}{Katherine Budreski}, \bibinfo{person}{Jonnie Dunne},
  \bibinfo{person}{Michael Winchell}, \bibinfo{person}{Richard~A Brain}, {and}
  \bibinfo{person}{Max Feken}.} \bibinfo{year}{2019}\natexlab{}.
\newblock \showarticletitle{A probabilistic co-occurrence approach for
  estimating likelihood of spatial overlap between listed species distribution
  and pesticide use patterns}.
\newblock \bibinfo{journal}{\emph{Integrated environmental assessment and
  management}} \bibinfo{volume}{15}, \bibinfo{number}{6}
  (\bibinfo{year}{2019}), \bibinfo{pages}{936--947}.
\newblock


\bibitem[Rogers and Hahn(2010)]%
        {rogers2010extended}
\bibfield{author}{\bibinfo{person}{David Rogers} {and} \bibinfo{person}{Mathew
  Hahn}.} \bibinfo{year}{2010}\natexlab{}.
\newblock \showarticletitle{Extended-connectivity fingerprints}.
\newblock \bibinfo{journal}{\emph{Journal of chemical information and
  modeling}} \bibinfo{volume}{50}, \bibinfo{number}{5} (\bibinfo{year}{2010}),
  \bibinfo{pages}{742--754}.
\newblock


\bibitem[Shrivastava(2016)]%
        {shrivastava2016simple}
\bibfield{author}{\bibinfo{person}{Anshumali Shrivastava}.}
  \bibinfo{year}{2016}\natexlab{}.
\newblock \showarticletitle{Simple and efficient weighted minwise hashing}.
\newblock \bibinfo{journal}{\emph{Advances in Neural Information Processing
  Systems}}  \bibinfo{volume}{29} (\bibinfo{year}{2016}).
\newblock


\bibitem[Subedi et~al\mbox{.}(2026a)]%
        {GeoLogHash2026}
\bibfield{author}{\bibinfo{person}{Alima Subedi}, \bibinfo{person}{Md
  Arifuzzaman}, {and} \bibinfo{person}{Satish Puri}.}
  \bibinfo{year}{2026}\natexlab{a}.
\newblock \showarticletitle{{GeoLogHash: Sparsity-Aware Exponential MinHashing
  for Top-$k$ Polygonal Search}}. In \bibinfo{booktitle}{\emph{Proceedings of
  the 34th ACM International Conference on Advances in Geographic Information
  Systems (SIGSPATIAL)}}.
\newblock


\bibitem[Subedi et~al\mbox{.}(2027)]%
        {SRMinHash}
\bibfield{author}{\bibinfo{person}{Alima Subedi}, \bibinfo{person}{Md
  Arifuzzaman}, {and} \bibinfo{person}{Satish Puri}.}
  \bibinfo{year}{2027}\natexlab{}.
\newblock \showarticletitle{{Square-Rejection MinHash: A Bounded Rejection
  Sampling Scheme for Shape Similarity Search (Accepted)}}. In
  \bibinfo{booktitle}{\emph{Proceedings of the 33rd ACM SIGKDD Conference on
  Knowledge Discovery and Data Mining V.1}}.
\newblock


\bibitem[Subedi et~al\mbox{.}(2025)]%
        {alimaGIS2025}
\bibfield{author}{\bibinfo{person}{Alima Subedi}, \bibinfo{person}{Sankalpa
  Pokharel}, {and} \bibinfo{person}{Satish Puri}.}
  \bibinfo{year}{2025}\natexlab{}.
\newblock \showarticletitle{{PolyMinHash: Efficient Area-Based MinHashing of
  Polygons for Approximate Nearest Neighbor Search}}. In
  \bibinfo{booktitle}{\emph{Proceedings of the 33rd ACM International
  Conference on Advances in Geographic Information Systems}}.
  \bibinfo{pages}{553--556}.
\newblock


\bibitem[Subedi et~al\mbox{.}(2026b)]%
        {polyss2026}
\bibfield{author}{\bibinfo{person}{Alima Subedi}, \bibinfo{person}{Matthew
  Schwennesen}, \bibinfo{person}{Oluwadamilola Durowoju}, {and}
  \bibinfo{person}{Satish Puri}.} \bibinfo{year}{2026}\natexlab{b}.
\newblock \showarticletitle{PolySS: A Compact Filter-and-Refine System for
  Efficient Approximate Polygon Similarity Search}. In
  \bibinfo{booktitle}{\emph{2026 IEEE International Conference on Big Data
  (BigData)}}.
\newblock


\bibitem[Tanimoto(1958)]%
        {tanimoto1958}
\bibfield{author}{\bibinfo{person}{Taffee~T Tanimoto}.}
  \bibinfo{year}{1958}\natexlab{}.
\newblock \showarticletitle{An elementary mathematical theory of classification
  and prediction}.
\newblock \bibinfo{journal}{\emph{IBM Internal Report}} (\bibinfo{year}{1958}).
\newblock


\bibitem[Wang et~al\mbox{.}(2023)]%
        {jaccardLossNeurips2023}
\bibfield{author}{\bibinfo{person}{Zifu Wang}, \bibinfo{person}{Xuefei Ning},
  {and} \bibinfo{person}{Matthew Blaschko}.} \bibinfo{year}{2023}\natexlab{}.
\newblock \showarticletitle{Jaccard metric losses: Optimizing the jaccard index
  with soft labels}.
\newblock \bibinfo{journal}{\emph{Advances in Neural Information Processing
  Systems}}  \bibinfo{volume}{36} (\bibinfo{year}{2023}),
  \bibinfo{pages}{75259--75285}.
\newblock


\bibitem[Wu et~al\mbox{.}(2020)]%
        {wu2020review}
\bibfield{author}{\bibinfo{person}{Wei Wu}, \bibinfo{person}{Bin Li},
  \bibinfo{person}{Ling Chen}, \bibinfo{person}{Junbin Gao}, {and}
  \bibinfo{person}{Chengqi Zhang}.} \bibinfo{year}{2020}\natexlab{}.
\newblock \showarticletitle{A review for weighted minhash algorithms}.
\newblock \bibinfo{journal}{\emph{IEEE Transactions on Knowledge and Data
  Engineering}} \bibinfo{volume}{34}, \bibinfo{number}{6}
  (\bibinfo{year}{2020}), \bibinfo{pages}{2553--2573}.
\newblock


\end{thebibliography}

\appendix

\section*{Appendix}\label{appendix}

The appendix provides additional details and evaluations using  cheminformatics fingerprints (Section~\ref{appendixChEMBL}), comparison with Maximum Inner Product Search (MIPS) (Section~\ref{app:mips}), Consistent Weighted Sampling (CWS) as an estimation baseline (Section~\ref{app:cws}), estimation at equal storage (Section~\ref{app:storage}), the effect of visiting order (Section~\ref{app:ordering}), agreement with exact polygon IoU (Section~\ref{app:lakes}), and proofs of the theoretical results (Section~\ref{appendix_proof}).

\begin{figure}[htb]
    \centering
    \includegraphics[width=0.8\linewidth]{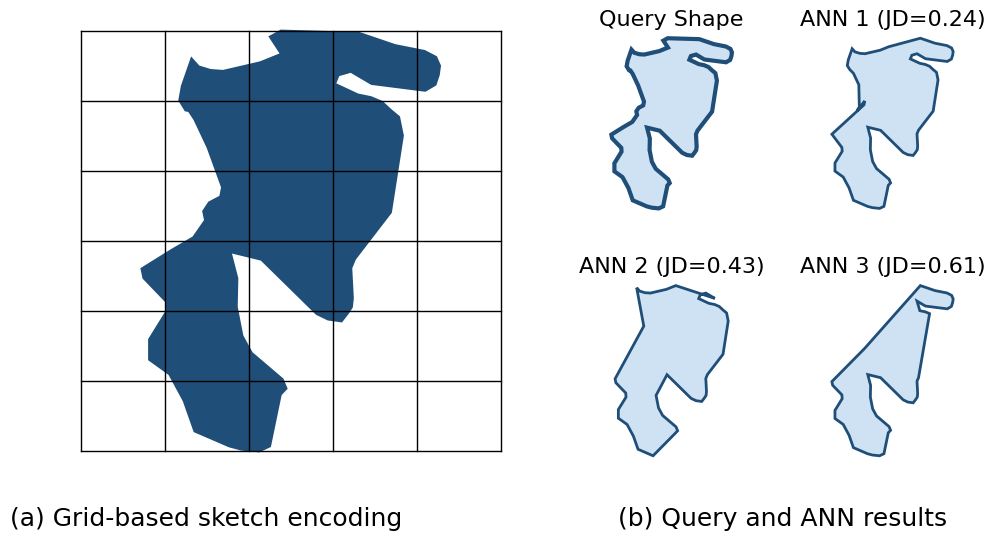}
    \caption{(a): Encoding a polygon using a uniform grid to generate a feature vector. 
    Each grid cell stores the occupancy ratio of the polygon within that cell. Here, the resulting feature vector has dimension $30$ ($6$ rows $\times$ $5$ columns). The sketch vector is constructed by traversing the grid from the top-left cell to the bottom-right cell in row-major order. Polygon grid vector with fractional occupancy values: the entries corresponding to the first grid row are $\{0.00, 0.55, 0.90, 0.72, 0.19\}$. (b): Example of approximate nearest-neighbor (ANN) retrieval for the top-3 shapes similar to the query shape. JD denotes the Jaccard distance. Similarity is computed as the IoU, the ratio of the area of intersection to the area of union of the query polygon and a candidate polygon.}
    \label{fig:grid}
\end{figure}

\textbf{Quadtree Vectors}. Figure~\ref{fig:grid} shows the process of encoding a polygonal shape using a grid and the top-K approximate nearest neighbor (ANN) search for polygonal data. %

\section{Evaluation with ChEMBL data}
\label{appendixChEMBL}
\textbf{Exact Search Recall and Latency}.
Performance of linear scan over signatures was evaluated using $180,000$ database vectors and $3,000$ test query vectors across signature lengths $L \in \{128, 256, 512\}$. At $L = 128$, the linear scan achieves a recall@10 of $73.0\%$ with an average query latency of $146\text{ ms}$. Scaling the signature length to $L = 256$ improves recall@10 to $80.4\%$ at a query processing time of $329\text{ ms}$. At $L = 512$, recall@10 reaches $85.4\%$ (with recall@1 of $84.6\%$ and recall@100 of $80.7\%$) at a query latency of $525\text{ ms}$. These measurements demonstrate that signature compression preserves nearest-neighbor structure while exhibiting predictable accuracy improvements as signature length increases.

\textbf{Sub-Linear Retrieval via LSH Banding}.
Sub-linear candidate retrieval was evaluated using locality-sensitive hashing (LSH) banding on $L = 512$ signatures under varying band ($r$) and row ($m$) allocations satisfying $r \times m = 512$. Conservative banding configurations such as $r = 64, m = 8$ yield a recall@10 of $34.9\%$ at a query latency of $0.04\text{ ms}$. The optimal operational configuration, $r = 128, m = 4$ (corresponding to a similarity threshold of $0.297$), achieves a recall@10 of $94.0\%$ and recall@100 of $74.1\%$ with an average query latency of $0.34\text{ ms}$, operating at approximately $2,941$ queries per second (QPS). Increasing the band count to $r = 256, m = 2$ further elevates recall@10 to $98.7\%$, though query latency increases to $28.8\text{ ms}$ ($\approx 35\text{ QPS}$) due to larger candidate bucket sizes.

\section{MIPS with exact reranking}
\label{app:mips}
Since $\Jprod(q,x)=\langle q,x\rangle/(\|q\|_1+\|x\|_1-\langle q,x\rangle)$, an inner-product (MIPS) index with exact $\Jprod$ reranking is a natural baseline (Table~\ref{tab:mips}; quadtree vectors, $100{,}000$ database vectors, $1{,}000$ queries, $L=512$). MIPS is stronger when the $L_1$ norms are nearly equal (large sets), as $\Jprod$ is then monotone in the inner product; when they vary (small sets), PUCS-LSH is far more accurate. PUCS-LSH queries/s exclude query hashing.

\begin{table}[h]
\centering
\caption{Recall@10 of MIPS with exact reranking and of PUCS-LSH $(r,m)$; for PUCS-LSH, the candidate fraction and queries/s in parentheses.}
\label{tab:mips}
\resizebox{\columnwidth}{!}{%
\begin{tabular}{lcccc}
\toprule
Method & Cemetery small & Sports small & Cemetery large & Sports large \\
\midrule
MIPS, 10 cand.   & 0.0\% & 0.0\% & 64.4\% & 67.5\% \\
MIPS, 100 cand.  & 0.1\% & 0.3\% & 95.9\% & 96.2\% \\
MIPS, 1000 cand. & 1.9\% & 1.7\% & 99.7\% & 99.2\% \\
PUCS-LSH $(64,8)$  & 94.4\% (24\%, 207) & 95.5\% (41\%, 139) & 99.4\% (15\%, 47) & 98.8\% (18\%, 45) \\
PUCS-LSH $(128,4)$ & 99.2\% (66\%, 62) & 99.8\% (73\%, 43) & 99.9\% (77\%, 28) & 100\% (69\%, 29) \\
\bottomrule
\end{tabular}}
\end{table}

\section{CWS as an estimation baseline}
\label{app:cws}
Consistent weighted sampling (CWS)~\cite{ioffe2010improved} estimates $\Jwt\ge\Jprod$. The two differ only where both vectors are fractional, so we compare on SureChEMBL and ZINC (Table~\ref{tab:cws}; $L=512$, $100{,}000$ database vectors, $1{,}000$ pairs per row; near-neighbor pairs pair each query with one of its true top-10 $\Jprod$ neighbors). CWS estimates $\Jwt$ accurately (MAE $0.009$--$0.016$ against the exact $\Jwt$), and therefore overestimates $\Jprod$, most on near neighbors, the pairs that matter for retrieval.

\begin{table}[h]
\centering
\caption{Estimation error of PUCS and CWS against the exact $\Jprod$ ($L=512$): MAE and correlation (corr.) on near-neighbor and random pairs.}
\label{tab:cws}
\setlength{\tabcolsep}{3pt}
\begin{tabular}{llcccccc}
\toprule
 & & \multicolumn{2}{c}{Mean} & \multicolumn{2}{c}{PUCS} & \multicolumn{2}{c}{CWS} \\
\cmidrule(lr){3-4}\cmidrule(lr){5-6}\cmidrule(lr){7-8}
Data & Pairs & $\Jprod$ & $\Jwt$ & MAE & corr. & MAE & corr. \\
\midrule
SureChEMBL & near   & 0.243 & 0.418 & 0.015 & 0.981 & 0.171 & 0.410 \\
           & random & 0.072 & 0.107 & 0.009 & 0.974 & 0.039 & 0.953 \\
ZINC       & near   & 0.197 & 0.475 & 0.016 & 0.933 & 0.271 & 0.190 \\
           & random & 0.106 & 0.184 & 0.013 & 0.938 & 0.080 & 0.876 \\
\bottomrule
\end{tabular}
\end{table}

\section{Estimation at equal storage}
\label{app:storage}
Because $\Jprod=\langle A,B\rangle/(\|A\|_1+\|B\|_1-\langle A,B\rangle)$, inner-product sketches with stored $L_1$ norms also estimate $\Jprod$. We compare them with PUCS at equal storage, counting $32$-bit words per vector, on synthetic polygon-occupancy vectors ($300$ pairs; $113$ non-zeros of $d=1024$, and $412$ of $d=2304$). For $b$-bit PUCS~\cite{li2010bbit} we store the lowest $b$ bits of a hash of each identifier $(r^\ast,k^\ast)$, so a budget holds $32/b$ times more hashes; unequal identifiers agree with probability $2^{-b}$, so $\hat J=(P-2^{-b})/(1-2^{-b})$, where $P$ is the fraction of matching $b$-bit values. Each priority sample~\cite{duffield2007priority} stores an index and a value (32+32 bits, or a compact $\lceil\log_2 d\rceil$-bit index with a 32- or 16-bit value), plus a threshold and the $L_1$ norm per vector.

Table~\ref{tab:storage} shows that PUCS has the advantage when the budget is small relative to the number of non-zeros, much of it from $b$-bit compression, while priority sampling becomes nearly lossless once the budget can hold essentially the whole vector. Unlike all of these sketches, PUCS hashes can also be bucketed directly for LSH.

\begin{table}[h]
\centering
\caption{MAE against the exact $\Jprod$ at equal storage ($32$-bit words per vector; $300$ pairs; norms are $L_1$ norms). In parentheses: the number of priority samples.}
\label{tab:storage}
\resizebox{\columnwidth}{!}{%
\begin{tabular}{lcccc}
\toprule
 & \multicolumn{2}{c}{$d=1024$ (11\%)} & \multicolumn{2}{c}{$d=2304$ (18\%)} \\
\cmidrule(lr){2-3}\cmidrule(lr){4-5}
Method & 64 words & 400 words & 64 words & 400 words \\
\midrule
PUCS, 32-bit & 0.035 & 0.017 & 0.042 & 0.019 \\
PUCS, 16-bit & 0.029 & 0.011 & 0.029 & 0.011 \\
PUCS, 2-bit  & 0.015 & 0.006 & 0.014 & 0.006 \\
SimHash + norms & -- & -- & 0.016 & 0.007 \\
CountSketch + norms & -- & -- & 0.096 & 0.033 \\
Priority, 32+32 & 0.098 (31) & 0.0003 (199) & 0.081 (31) & 0.027 (199) \\
Priority, compact+32 & 0.074 (47) & 0.0000 (303) & 0.065 (45) & 0.014 (289) \\
Priority, compact+16 & 0.036 (76) & 0.0000 (489) & 0.053 (70) & 0.004 (454) \\
\bottomrule
\end{tabular}}
\end{table}

\section{Effect of the visiting order}
\label{app:ordering}
Table~\ref{tab:ordering} compares PUCS with and without the decreasing visiting order of Proposition~\ref{prop:runtime} on $300$ pairs with $L=400$ hashes (Python implementation). The hashes are identical in both cases ($240{,}000$ of $240{,}000$ on every dataset), so accuracy is unchanged. The RMSE of $0.019$--$0.023$ matches the binomial standard deviation $\sqrt{\Jprod(1-\Jprod)/L}\approx0.024$.

\begin{table}[h]
\centering
\caption{PUCS without $\rightarrow$ with the decreasing visiting order: arrivals generated per hash and total hashing time; correlation and RMSE against the exact $\Jprod$ ($300$ pairs, $L=400$).}
\label{tab:ordering}
\setlength{\tabcolsep}{4pt}
\begin{tabular}{lcccc}
\toprule
Data ($d$) & Corr. & RMSE & Arrivals/hash & Time (s) \\
\midrule
Cemetery (244)  & 0.996 & 0.023 & $434 \rightarrow 5.0$  & $141 \rightarrow 122$ \\
Cemetery (1144) & 0.993 & 0.020 & $1478 \rightarrow 6.5$ & $1165 \rightarrow 588$ \\
Sports (238)    & 0.997 & 0.019 & $324 \rightarrow 4.7$  & $140 \rightarrow 125$ \\
Sports (1084)   & 0.994 & 0.020 & $1347 \rightarrow 6.4$ & $623 \rightarrow 550$ \\
\bottomrule
\end{tabular}
\end{table}

\section{Agreement with exact polygon IoU}
\label{app:lakes}
We sample $3{,}000$ polygons from \textit{Lakes}, compute the exact IoU $J_{\mathrm{poly}}$ of each pair from the polygon geometries, and compare it with $\Jwt$ and $\Jprod$ computed from the $1102$-dimensional quadtree vectors, on the $K$ nearest neighbors of each polygon (Table~\ref{tab:lakes_k_values}). $\Jprod$ has the higher correlation with the exact IoU at every $K$, so it ranks neighbors more faithfully, while $\Jwt$ has the lower MSE. This matches Lemma~\ref{lem:iou_bounds}: $\Jprod$ has the smaller worst-case error, but $\Jwt$ can be closer on average.

\begin{table}[h]
\centering
\caption{Correlation (Corr.) and MSE of $\Jwt$ and $\Jprod$ against the exact polygon IoU on the top-$K$ neighbors in \textit{Lakes} (1102-dimensional quadtree vectors).}
\label{tab:lakes_k_values}
\begin{tabular}{ccccc}
\toprule
 & \multicolumn{2}{c}{$\Jwt$} & \multicolumn{2}{c}{$\Jprod$} \\
\cmidrule(lr){2-3}\cmidrule(lr){4-5}
$K$ & Corr. & MSE & Corr. & MSE \\
\midrule
1    & 0.9605 & 0.00279 & 0.9678 & 0.00361 \\
2    & 0.9601 & 0.00291 & 0.9659 & 0.00373 \\
5    & 0.9575 & 0.00325 & 0.9624 & 0.00401 \\
10   & 0.9539 & 0.00367 & 0.9586 & 0.00439 \\
100  & 0.9376 & 0.00543 & 0.9410 & 0.00596 \\
1000 & 0.8974 & 0.00680 & 0.8988 & 0.00696 \\
\bottomrule
\end{tabular}
\end{table}

\section{Theoretical results}
\label{appendix_proof}
\subsection{Relationship between $J_{\mathrm{prod}}$ and Inner Product}
A further motivation for the Product Jaccard similarity arises from its
relationship to the Hilbert inner product. $J_{\mathrm{prod}}$ is a strictly increasing reparameterization of the inner product on normalized vectors. If
$p,q\in\Delta^{d-1}$ are probability vectors obtained by normalizing
fractional occupancy vectors, then $J_{\mathrm{prod}}$ admits the closed form
\[
J_{\mathrm{prod}}(p,q)=\frac{\langle p,q\rangle}{2-\langle p,q\rangle},
\]
where $\langle p,q\rangle=\sum_r p_r q_r$ is the standard inner product.
Since the function $t \mapsto \frac{t}{2-t}$ is strictly increasing,
$J_{\mathrm{prod}}$ preserves the ordering induced by the inner product.

In contrast, the weighted Jaccard similarity
\[
J_{\mathrm{wt}}(p,q)=\frac{1-\mathrm{TV}(p,q)}{1+\mathrm{TV}(p,q)},
\qquad
\mathrm{TV}(p,q)=\tfrac12\sum_r |p_r-q_r|
\]
is monotone with respect to total variation (TV) distance.  Because
$\ell_1$ geometry and inner-product geometry induce different similarity
orderings, the two measures may rank object pairs differently.
Thus $J_{\mathrm{prod}}$ provides a Jaccard-style similarity that remains
aligned with inner-product similarity, which is commonly used in
optimization, kernel methods, and embedding models.

\subsection{Proof of Proposition~\ref{sec:triangleInqProof} (Triangle Inequality)}
\label{prop:triangle}

\begin{proof}
For $x, y \in [0,1]^d$ let
\[
  N(x,y) = \sum_i \bigl(x_i + y_i - 2x_i y_i\bigr), \qquad
  U(x,y) = \sum_i \bigl(x_i + y_i - x_i y_i\bigr),
\]
so that $d_{\mathrm{prod}}(x,y) = N(x,y)/U(x,y)$. Both $N$ and $U$ are
defined on all of $[0,1]^d$, including $\mathbf{0}$.

\emph{(i) $N$ obeys the triangle inequality on $[0,1]^d$.}
For each coordinate and any $x_i, y_i, z_i \in [0,1]$,
\begin{multline*}
  (x_i + y_i - 2x_i y_i) + (y_i + z_i - 2y_i z_i) - (x_i + z_i - 2x_i z_i) \\
  = 2\bigl[\, y_i(1-x_i)(1-z_i) + (1-y_i)\,x_i z_i \,\bigr] \;\ge\; 0 .
\end{multline*}
Summing over $i$ gives $N(x,z) \le N(x,y) + N(y,z)$ for all
$x, y, z \in [0,1]^d$. Equivalently, $N(x,y)$ is the expected Hamming
distance between independent Bernoulli realizations of $x$ and $y$.

\emph{(ii) Steinhaus form.}
Since $N(x,\mathbf{0}) = \|x\|_1$, we have
$2\,U(x,y) = N(x,\mathbf{0}) + N(y,\mathbf{0}) + N(x,y)$, and hence
\[
  d_{\mathrm{prod}}(x,y)
  = \frac{2\,N(x,y)}{N(x,\mathbf{0}) + N(y,\mathbf{0}) + N(x,y)} ,
\]
that is, $d_{\mathrm{prod}}$ is the Steinhaus transform of $N$ based at
$\mathbf{0}$~\cite{marczewski1958certain}.

\emph{(iii) Triangle inequality.}
Let $x, y, z \neq \mathbf{0}$ and write
$p = N(x,y)$, $q = N(y,z)$, $r = N(x,z)$,
$\alpha = \|x\|_1$, $\beta = \|y\|_1$, $\gamma = \|z\|_1$.
Applying (i) to triangles through $\mathbf{0}$ gives
$\beta \le \alpha + p$ and $\beta \le \gamma + q$.
The map $t \mapsto 2t/(c+t)$ is non-decreasing on $t \ge 0$ for
$c = \alpha + \gamma > 0$, and $r \le p + q$ by (i). With
$D = \alpha + \gamma + p + q$,
\begin{align*}
  d_{\mathrm{prod}}(x,z) &= \tfrac{2r}{\alpha+\gamma+r}
    \le \tfrac{2p}{D} + \tfrac{2q}{D} \\
  &\le \tfrac{2p}{\alpha+\beta+p} + \tfrac{2q}{\beta+\gamma+q}
    = d_{\mathrm{prod}}(x,y) + d_{\mathrm{prod}}(y,z),
\end{align*}
where the second inequality holds term by term because
$\alpha + \beta + p \le D$ (from $\beta \le \gamma + q$)
and $\beta + \gamma + q \le D$ (from $\beta \le \alpha + p$).
All denominators equal $2U(\cdot,\cdot) > 0$.
\end{proof}

\end{document}